\documentclass[amsmath, amssymb, aps, prfluids]{revtex4-2}
\usepackage[utf8]{inputenc}
\usepackage{graphicx}
\usepackage{subcaption}
\usepackage{hyperref}
\usepackage{siunitx}
\usepackage{xcolor}
\usepackage{xcolor} 
\definecolor{pdm}{HTML}{24837B}

\begin{document}

\title{Moisture dynamics and inertial-particle clustering in multiphase stratified turbulence}

\author{G. Fainsod and P.D. Mininni}

\affiliation{
Universidad de Buenos Aires (UBA), Facultad de Ciencias Exactas y Naturales, Departamento de Física, Ciudad Universitaria, 1428 Buenos Aires, Argentina, and\\
CONICET-UBA, Instituto de Física Interdisciplinaria y Aplicada (INFINA), Ciudad Universitaria, 1428 Buenos Aires, Argentina}

\begin{abstract}
The dynamics of inertial particles in turbulent flows plays a central role in atmospheric and environmental processes. While preferential concentration and clustering of inertial particles have been extensively studied in homogeneous and isotropic turbulence, less is known about their behavior in stratified moist flows where turbulence coexists with gravity waves and phase transitions. We investigate the transport and clustering of inertial particles in three-dimensional direct numerical simulations of a moist Boussinesq model that includes water vapor, liquid water, and latent heat release. Simulations reveal the emergence of strongly anisotropic turbulent states characterized by layered moisture structures and the coexistence of turbulence-dominated and wave-dominated regions. We analyze particle transport through mean-square displacements and multi-particle dispersion, showing that stratification enhances horizontal transport while suppressing vertical motion. Using three-dimensional Voronoï tessellations, we quantify preferential concentration and show that clustering depends on both particle inertia and the degree of moist stratification. Beyond the classical tendency of inertial particles to accumulate in strain-dominated regions, clustering is also influenced by moisture structures: a second-order correction in the particle response time couples the divergence of the particle velocity to buoyancy gradients, and its contribution is non-negligible for the more inertial particles. Clustering is strongest in turbulence-dominated layers, while in the wave-dominated layers found near the interfaces separating vapor-rich and liquid-water-rich regions it is weaker but persists. The results suggest that phase transitions and the spatial organization of moisture can provide an additional mechanism affecting particle clustering in turbulence.
\end{abstract}

\maketitle

\section{Introduction}

Clouds cover a substantial fraction of the Earth's atmosphere and play a key role in regulating the planet's energy balance and hydrological cycle,
but their macroscopic properties (extent, precipitation efficiency, radiative forcing) emerge from microphysical and turbulent processes acting over small spatial and temporal scales~\cite{Bodenschatz2010,Shaw}. In warm clouds, the first droplets formed by condensation have a diameter
of 10 to 20 micrometers, and this process governs their growth up to a radius of 30 micrometers~\cite{Saito2018}. Growth by collision and coalescence
takes over, driven by droplet inertia~\cite{Jin2010,Saffman1956,Sundaram1994a,Sundaram1994b,Sundaram1999,Obligado2014},
settling~\cite{Ayala2007,Ayala2008,Franklin2007}, hydrodynamic interactions~\cite{Ayala2007,Onishi2015},
and turbulent fluctuations~\cite{Bec2006,Bec2011,Biferale2005,Chun2005,deAlmeida1979,Falkovich2002,Falkovich2004,Saw2012a,Saw2008,Saw2012b,Balkovsky2001}. 
Producing rain requires droplets to grow to 1 millimeter in just 30 minutes, the typical timescale observed in nature. 
But models that ignore turbulence and assume uniformly distributed droplets, relying solely on gravity-driven collisions, predict growth 
timescales an order of magnitude too slow~\cite{Grabowski}. Turbulence-induced preferential concentration, or clustering, is believed to 
close much of this gap by increasing local collision rates~\cite{Bec}.

The bulk of our quantitative understanding of inertial particle clustering comes from studies of stationary, isotropic, and homogeneous turbulence (HIT)~\cite{Benzi}, supported by laboratory particle-tracking experiments and high-resolution numerical simulations 
that have clarified how particle inertia interacts with strain-dominated flow regions to produce clustering~\cite{Toschi,Fornari,Bec}. 
While these idealized conditions have been essential for isolating the basic physics of clustering, they are not representative of the atmosphere, 
where turbulence is anisotropic, inhomogeneous, and statistically non-stationary. Recently several studies have extended this research 
to more realistic geophysical and atmospheric flow configurations, both numerically and experimentally, targeting, e.g., flows relevant to volcanic clouds~\cite{Zapata,Ichihara}.

Gravity introduces a stable density gradient in the atmosphere, so a natural step beyond HIT is stratified turbulence \cite{Smith_2002, riley2003dynamics, Waite_2013}. 
In stratified flows horizontal length scales grow while vertical motion is suppressed, 
and the flow organizes into vertically layered structures with enhanced vertical shear---effects that intensify with Reynolds 
number~\cite{riley2003dynamics}. Depending on the relative strength of shear and stratification, the flow can display Kelvin–Helmholtz instabilities, 
wave-dominated regions, or convective overturning. Unlike HIT, dissipation in stratified turbulence is also highly intermittent, concentrated in localized 
shear and overturning events~\cite{Feraco_2018, marino2022turbulence}. These structural changes affect strain and vorticity, which govern particle clustering, but this remains mostly studied in dry flows \cite{vanAartrijk2008, van_Aartrijk_2010, Sozza_2018, Sujovolsky_2018b, Reartes_2023}.

The atmosphere is not dry: phase transitions between water vapor and liquid water, and the associated release and absorption of latent heat, add an 
energy source and a structural complexity absent from dry stratified turbulence~\cite{Marsico}. Different studies, based on different atmospheric models, 
incorporate moisture into the Boussinesq equations in different ways \cite{Spyksma_2006, Marsico}. Varying the scale of the domain allows for studies of limited vertical 
extent~\cite{Bretherton1987,Bretherton1988} or encompassing the entire atmospheric column~\cite{Grabowski1991,Grabowski1993,Carpenter1998}, the 
latter requiring a greater number of equations to incorporate the processes involved. An example of this would be considering two phases, 
such as liquid and gas, or, more generally, incorporating ice formation~\cite{Seifert2001,Seifert2006}. 
Most of these studies describe water as continuous fields. Turbulence-resolving simulations in which each particle is evolved with its own equation of motion have, in moist flows, mostly addressed droplet growth and evaporation in isotropic turbulence or at cloud–clear-air interfaces \cite{Lanotte_2009, Kumar_2014, Gotzfried_2017}. How moist stratified turbulence, with its layered structure and coexisting turbulent and wave-dominated regions, affects the transport and clustering of inertial particles remains largely unexplored.

In this work we address this problem by asking: how do phase transitions and moist stratification modify inertial particle clustering compared 
with dry stratified turbulence or HIT? We investigate the transport and clustering of inertial particles using three-dimensional direct numerical 
simulations of a homogeneous moist Boussinesq model that includes water vapor, liquid water, and latent heat release \cite{Marsico}.
Two cases with different saturation are considered; the least saturated case is used as a reference as the model reduces to the case of dry stratification when the unsaturated and saturated phases are equally stratified. 
This approach allows us to isolate how the interaction between stratification, turbulence, and phase changes determines the spatial organization of 
moisture and, in turn, the accumulation of inertial particles, while using a simple numerical set up.
Because moist stratified turbulence differs fundamentally from HIT---developing layered moisture structures and a coexistence of 
turbulence and wave dominated regions---we first characterize the turbulent state in our simulations. 
We then examine particle transport through mean-square displacement and multi-particle dispersion, 
establishing how stratification and inertia jointly affect horizontal and vertical motion. Only with this characterization in hand do we turn 
to clustering itself, using three-dimensional Voronoï tessellations to quantify how particle inertia and moist stratification---particularly 
the presence of vapor–liquid transitions---control preferential concentration. It is important to note that while broadly motivated by cloud physics, our system is heavily simplified, and in this study we only attempt to understand particle clustering in the presence of moisture while considering an idealized (and limited) description of moist turbulence and particle dynamics. 

\section{Methods}

\subsection{The moist Boussinesq fluid model}

To incorporate moisture and phase changes into a Boussinesq approximation we adopt the moist Boussinesq model by Marsico et al.~\cite{Marsico} (see also \cite{Zapata_2026} for an application to volcanic clouds with moisture sources). The model allows integration in periodic domains by assuming a uniform vertical gradient of the equivalent potential temperature. While this is very useful to study turbulence, the approximation is not strictly valid throughout the troposphere, where the stratification exhibits significant vertical
variability. Nevertheless, we will consider not too large vertical domains in order to resolve the turbulence, following similar idealizations commonly used in studies of moist convection.

In this model, each parcel can have a fraction of water vapor or of liquid water. A saturation mixing ratio is prescribed and assumed to depend only on $z$, such that when a parcel becomes saturated, all the excess water becomes liquid on a very fast time scale (faster than the fluid dynamics). The governing equations are \cite{Marsico}
\begin{equation}
        \frac{D{\bf u}}{Dt} = -\boldsymbol{\nabla} \left(\frac{p}{\rho_0}\right) + (b_u\Theta_u + b_s\Theta_s)\hat{\boldsymbol{z}} + \nu \nabla^2 {\bf u} + {\bf f},
        \label{eq:Boussinesq_moist}
\end{equation}
\begin{equation}
        \frac{D b_u}{Dt} = -N_u^2w + \kappa \nabla^2b_u,
        \label{eq:B_u}
    \end{equation}
\begin{equation}
        \frac{D b_s}{Dt} = -N_s^2w + \kappa \nabla^2b_s,
        \label{eq:B_s}
\end{equation}
where $D/Dt = \partial/\partial t + {\bf u} \cdot \boldsymbol{\nabla}$, ${\bf u}$ is the fluid velocity field (with $\boldsymbol{\nabla} \cdot {\bf u} = 0)$, ${\bf f}$ is an external force, $p$ is the correction to the background hydrostatic pressure, $\rho_0$ is the mean mass density, $b_u$ is the buoyancy of the unsaturated phase, $b_s$ is the buoyancy of the saturated phase, $w={\bf u} \cdot \hat{\boldsymbol{z}}$ is the vertical velocity, $\nu$ is the kinematic viscosity, $\kappa$ is the diffusivity (which we assume the same for both phases), $\Theta_u = \Theta(b_u-b_s)$ where $\Theta$ is the Heaviside function, and $\Theta_s = 1 - \Theta_u$. Finally, $N_u$ and $N_s$ are the Brunt-Väisälä (or buoyancy) frequencies of the unsaturated and saturated phases respectively. They control how stratified each phase is, and once $N_u$ is fixed, values of $N_s \lesssim N_u$ correspond to cooler (or less saturated) atmospheres, while even smaller values of $N_s$ correspond to warmer (or more saturated) cases. More details on this model can be found in Appendix \ref{app:model}.

\subsection{The particle model}

Particle dynamics are computed by solving the Maxey-Riley-Gatignol equation \cite{Maxey1983} for heavy point particles,\begin{equation}
    \frac{d{\bf v}}{dt} = \frac{1}{\tau_p}[{\bf u}({\bf x}_p,t) - {\bf v}] - g \left(1 - \frac{\rho}{\rho_p}\right)\hat{\boldsymbol{z}},
    \label{eq:Maxey}
\end{equation}
where $\tau_p$ is the particle Stokes time, ${\bf v}$ is the particle velocity, ${\bf u}({\bf x}_p,t)$
is the fluid velocity at the particle position $\boldsymbol{x}_p$, $\rho_p$ is the particle density, and $\rho/\rho_p \approx \rho_0/\rho_p$. Particles are one-way coupled, i.e., they are affected by the fluid but do not affect the fluid back \cite{Good2014}.  

\begin{table}
\centering
\caption{Parameters of the simulations. Two fluid configurations are considered, each with three sets of particles. $N_s/N_u$ is the ratio of saturated to unsaturated buoyancy frequencies, $\nu$ is the viscosity, $\tau_\eta$ the Kolmogorov timescale (units are based on $U_0$ and $L_0$). $\textrm{Re}$ is the Reynolds number, $\textrm{Re}_\lambda$ is the Taylor-microscale Reynolds number. $\textrm{Fr}_\parallel$ and $\textrm{Fr}_\perp$ are the parallel and perpendicular Froude numbers. $\textrm{St}$ is the particle Stokes number (particles with increasing $\textrm{St}$ are labeled as small or S, medium or M, and large or L), and $\textrm{Ro}$ is the Rouse number.}
\label{tab:parameters}
\begin{ruledtabular}
\begin{tabular}{lccccccccc}
Sets & $N_s/N_u$ & $\nu /(U_0 L_0)$ & $\tau_\eta U_0/L_0$ & $\textrm{Re}$ & $\textrm{Re}_\lambda$ & $\textrm{Fr}_\parallel$ & $\textrm{Fr}_\perp$ & $\textrm{St}$ & $\textrm{Ro}$ \\
\hline
Set 1 (S) &      &                      &       &        &     &       &       & 0.059 & 0.02 \\
Set 2 (M) & 0.76 & $3.8 \times 10^{-4}$ & 0.042 & 6500 & 360 & 0.077 & 0.034 & 0.30  & 0.11 \\
Set 3 (L) &      &                      &       &        &     &       &       & 0.48  & 0.33 \\
\hline
Set 4 (S) &      &                      &       &        &     &       &       & 0.067 & 0.02 \\
Set 5 (M) & 0.32 & $3.8 \times 10^{-4}$ & 0.037 & 3800 & 310 & 0.075 & 0.027 & 0.34  & 0.11 \\
Set 6 (L) &      &                      &       &        &     &       &       & 0.54  & 0.33 \\
\end{tabular}
\end{ruledtabular}
\end{table}

\subsection{Numerical simulations and parameters}

We solved Eqs.~\eqref{eq:Boussinesq_moist}-\eqref{eq:Maxey} in a
three-dimensional periodic box of size $L_x \times L_y \times L_z = 2\pi L_0 \times 2\pi L_0 \times \pi L_0$ where $L_0$ is a unit length, using a high-order
parallel pseudo-spectral method with high-order spline interpolation schemes for the particles, as implemented in the GHOST code ~\cite{Mininni2011,Rosenberg2020}.
Turbulence was sustained using a Taylor-Green force, a flow that has been used before in the study of dry stably stratified turbulence (DSST) \cite{riley2003dynamics}, and given by
\begin{equation}
    {\bf f} = F_0 \left[ \sin x \cos y \cos\left(\frac{L_x}{L_z}z\right)\hat{\bf x} -\cos x \sin y \cos\left(\frac{L_x}{L_z}z\right)\hat{\bf y}\right],
    \label{eq:TaylorGreen}       
\end{equation}
where $F_0 \approx 0.38 \, U_0^2/L_0$ is the forcing amplitude and $U_0$ is a unit velocity. This forcing generates a mostly balanced horizontal flow, with planes with strong shear at $z \approx \pi L_0/4$ and $z \approx 3\pi L_0/4$. 
The fact that the geometry of the flow pins these layers at known heights will help the analysis. 
All the results we show stem from simulations with $1024 \times 1024 \times 512$ grid points. As the fluid model has Heaviside functions (note however that all fields are continuous, although the derivative of the total buoyancy term in Eq.~\eqref{eq:Boussinesq_moist} may not be), we verified numerical convergence by performing simulations with 
$512 \times 512 \times 256$, $256 \times 256 \times 128$, and $128 \times 128 \times 64$ grid points. We used $\nu = \kappa$, and adjusted $\nu$ to have well resolved simulations, i.e., $k_\textrm{max} \eta > 1$, where $k_\textrm{max}$ is the maximum resolved wave number, $\eta = (\nu^3/\epsilon)^{1/4}$ is the Kolmogorov dissipation scale, and $\epsilon$ is the energy injection rate.

The level of turbulence in the flow is characterized by the Reynolds number, $\textrm{Re}$, and the Taylor-microscale Reynolds number, $\textrm{Re}_\lambda$, defined as
\begin{equation}
    \textrm{Re} = \frac{u_{rms}\,L}{\nu}, \,\,\,\,
    \textrm{Re}_\lambda = \frac{u_{rms}\,\lambda}{\nu}, \,\,\,\,
    \lambda = \sqrt{\frac{15\,\nu\,u_{rms}^2}{\epsilon}},
\end{equation}
where $u_{rms} = \langle|{\bf u}|^2/3 \rangle^{1/2}$ is the fluid r.m.s.~velocity, $L = (4\pi/3 u_{rms}^2) \int E(k)/k \, dk$ is the flow integral length scale, and 
$\lambda$ is the Taylor microscale. We used $\nu = 3.8 \times 10^{-4} \, U_0 L_0$ in all simulations with $1024 \times 1024 \times 512$ grid points, which resulted in the Reynolds numbers listed in table \ref{tab:parameters}. The simulations were performed at fixed $\nu$; changing $N_s$ results in differences in $\textrm{Re}$, and smaller differences in $\textrm{Re}_\lambda$, between the two runs.

We fixed the buoyancy frequency of the unsaturated phase to $N_u = 10 \, U_0 L_0^{-1}$, and considered two values of $N_s$: $N_s=0.76N_u$ which corresponds to a less saturated (colder) situation, and $N_s=0.32N_u$ which corresponds to a more saturated (warmer) set up. The level of stratification can be measured by the Froude numbers,
\begin{equation}
    \textrm{Fr}_\perp     = \frac{U_\perp}{N_u L_\perp}, \,\,\,\,
    \textrm{Fr}_\parallel = \frac{U_\perp}{N_u L_\parallel},
\end{equation}
where $L_\perp$ and $L_\parallel$ are respectively the flow integral scales in the direction perpendicular and parallel to gravity, computed using the anisotropic spectra $E(k_\perp)$ and $E(k_\parallel)$, and $U_\perp$ and $U_\parallel$ are typical velocities in the perpendicular and parallel directions. The values of these two dimensionless numbers are listed in table \ref{tab:parameters}.

The parameters listed so far result in two configurations for the fluid, one colder and one warmer. In each of these two configurations, we seeded the flow with the same three sets of particles (resulting in a total of six sets, see table \ref{tab:parameters}). Particles are randomly placed and with the same initial velocity as the fluid element in its position. Each set has $10^6$ particles and is characterized by the particles' response time (which we set as $\tau_p = 2.5 \times 10^{-3}$, $1.25 \times 10^{-2}$, and $2 \times 10^{-2}$ in units of $L_0 U_0^{-1}$), and by the value of $g(1-\rho_0/\rho_p)$ (note that to integrate the equations, we do not need to prescribe $g$ and $\rho_0/\rho_p$ independently). We can characterize the particles with two dimensionless numbers,
\begin{equation}
    \textrm{St} = \frac{\tau_p}{\tau_\eta}, \,\,\,\,
    \textrm{Ro} = \frac{W}{u_{rms}} ,
\end{equation}
where $\textrm{St}$ is the Stokes number and $\tau_\eta = (\nu/\epsilon)^{1/2}$ is the Kolmogorov timescale, and $\textrm{Ro}$ is the Rouse number with $W = \tau_p g (1-\rho_0/\rho_p)$ the terminal velocity of the particles in the fluid at rest. Table \ref{tab:parameters} lists the values for all sets of particles. In both simulations $u_{rms} \approx 0.9$. The sets of particles 1, 2, 4 and 5 have $g(1-\rho_0/\rho_p) = 8$, while sets 3 and 6 have $g(1-\rho_0/\rho_p) = 15$ (in units of $U_0^2/L_0$) to explore slightly larger values of $\textrm{Ro}$. As $\tau_\eta$ differs by a little bit in the two fluid configurations, the particle sets with the same $\tau_p$ also have slightly different St, but as differences are small we will compare particles with the same $\tau_p$ between the two saturation levels. The particle Reynolds number, $\textrm{Re}_p = (18 \tau_p /\nu)^{1/2} (\rho_0 /\rho_p)^{1/2} | {\bf u} - {\bf v}|$ is, for $\rho_0 /\rho_p \approx 1/800$, smaller than 1 in all cases. Applications with $\rho_0 /\rho_p$ closer to unity would require using a nonlinear drag model for the particles in the cases with $\textrm{St} \gtrsim 0.3$.

\subsection{Reference dimensional parameters}

While our setup is simplified and does not intend to reproduce realistic atmospheric flows, the choice of parameters is still inspired in atmospheric conditions. Typical values of the buoyancy frequency for the unsaturated phase in the atmosphere are $N_u \approx 0.015$--$0.035$ s$^{-1}$, while $N_s$ can typically vary from $4.5 \times 10^{-3}$ s$^{-1}$ to $0.011$ s$^{-1}$ in warmer to cooler conditions respectively \cite{Marsico, Zapata_2026}. For a domain with a horizontal length of $2\pi L_0 = 10$ km and for a typical horizontal velocity $U_0 = 5$ m s$^{-1}$, a typical Froude number is $\textrm{Fr}_\perp \approx 0.03$. Of course, Reynolds numbers and the scale separation in our simulation are much smaller than those found in the atmosphere.

\begin{figure} 
    \centering
        \centering
        \includegraphics[width=\linewidth]{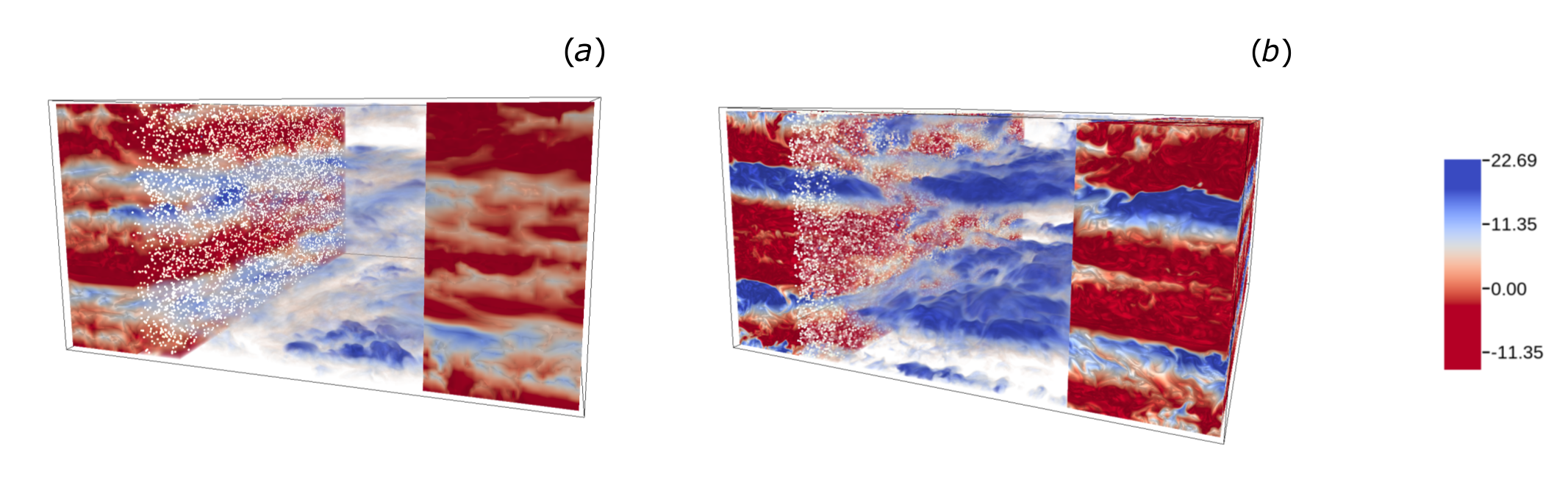}
    \caption{Spatial distribution of the $b_s - b_u$ field for the (a) $N_s/N_u = 0.76$ and (b) $N_s/N_u = 0.32$ simulations. For clarity, only the positive (saturated) $b_s - b_u$ region is shown in the central cross-section, alongside the particle distribution on an arbitrary $xz$-plane. The stratified structure of the field is evident: on average two layers exhibit strong liquid water content, indicated in blue colors.}
    \label{fig:Fig1}
\end{figure}

For the particles, we consider as a reference typical values for cloud droplets \cite{Shaw}. In the atmosphere, $\tau_\eta$ varies between $0.02$ s and $0.18$ s, and typical values of $\tau_p$ are between $1.6 \times 10^{-3}$ s to $1.8 \times 10^{-2}$ s for droplets with radius between $12$ to $40$ $\mu$m, which result in Stokes number in the range 0.01 and 0.9. Finally, the terminal velocity of these droplets varies between $W \approx 0.015$ m s$^{-1}$ to $0.15$  m s$^{-1}$, while a typical vertical fluid velocity is $0.5$ m s$^{-1}$, resulting in $\textrm{Ro} \approx 0.03$ to $0.3$.
As our simulations cannot reach the scale separation of atmospheric turbulence, it is important to highlight that we do not attempt to match the dimensional time scales of the droplets, and instead choose the particle parameters such that the dimensionless numbers St and Ro, which control the particle response to the smallest eddies and the relative importance of settling, fall within the atmospheric range. A consequence of this choice is that ratios between particle and large-scale time scales, such as $\tau_p N_u$, are larger in the simulations than in the atmosphere.

\begin{figure}
    \centering
    \includegraphics[width=0.45\linewidth]{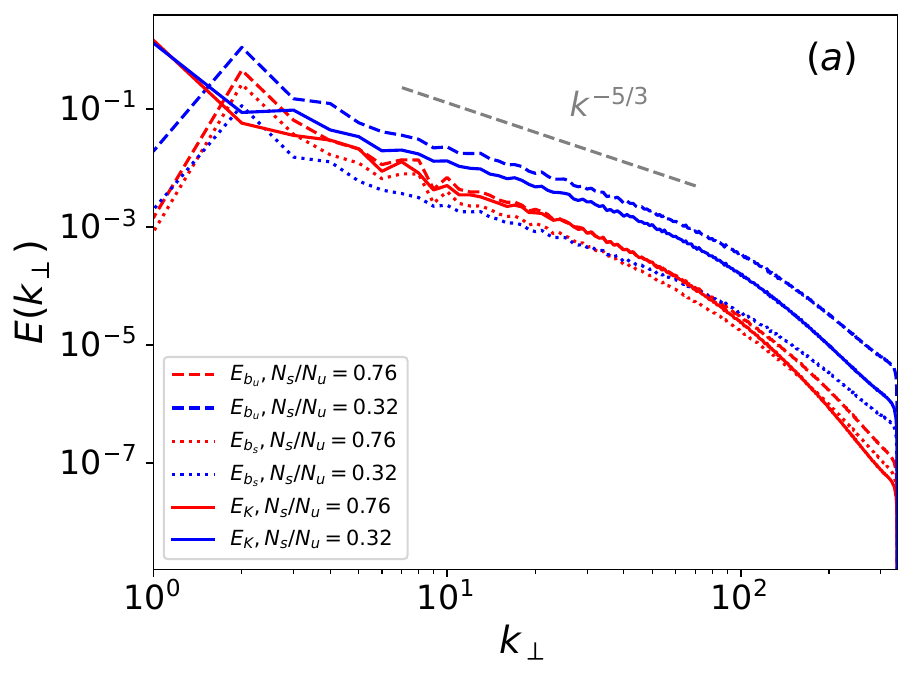}
    \includegraphics[width=0.45\linewidth]{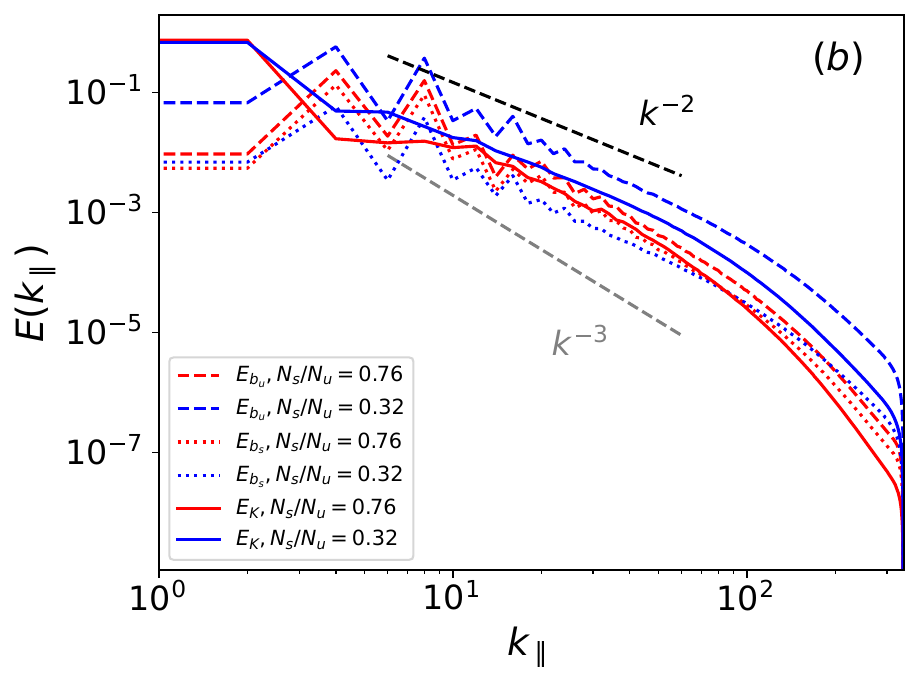}
    \caption{(a) Perpendicular and (b) parallel kinetic ($E_K$), unsaturated ($E_{b_u}$) and saturated ($E_{b_s}$) buoyancy energy spectra, for the simulations with $N_s/N_u = 0.32$ and $0.76$ (see labels). For the perpendicular spectrum, a $k^{-5/3}$ power law is shown as a reference, while for the parallel spectrum $k^{-2}$ and $k^{-3}$ power laws are shown.}
    \label{fig:Fig2}
\end{figure}

\section{Results}

\subsection{Characterization of moist turbulence}

The fluid model was studied in \cite{Marsico}. As few studies have considered the behavior of turbulence in this model, we start by characterizing flow properties and comparing with dry stably stratified turbulence (DSST), for which extensive results already exist in the literature. Figure \ref{fig:Fig1} shows a three-dimensional rendering of $b_s - b_u$ for the simulations with $N_s/N_u = 0.76$ (cooler, or less saturated), and $N_s/N_u = 0.32$ (warmer, or more saturated). Regions with $b_s > b_u$ are saturated and exhibit liquid water content. Note the anisotropy and the presence of strata, with overturning events and local convection more clearly visible in the more saturated case. The vertical position of the layers is heavily influenced by the Taylor-Green forcing, as will be discussed later.

In the following we consider spectra, quantify anisotropy, and how unstable the flow is. Figure \ref{fig:Fig2} shows the spectra of the kinetic energy $|{\bf u}|^2/2$, unsaturated potential energy $b_u^2/(2 N_u^2)$, and saturated potential energy $b_s^2/(2 N_s^2)$, for the cooler and warmer cases.  The perpendicular spectra exhibit a power law compatible with a $-5/3$ exponent, consistent with DSST \cite{riley2003dynamics, Waite_2013, Sujovolsky2018}. The parallel spectra behave differently; while previous studies in DSST report a $-3$ power law in this direction \cite{vanAartrijk2008, Waite_2013}, the presence of moisture changes the scaling, shifting it towards a $-2$ slope, except for the case of the cooler atmosphere (with a stronger stratification in the saturated phase) that approaches a $-3$ slope. This result can be expected, as a cooler (or less saturated) atmosphere approaches the behavior of the dry case \cite{Zapata_2026}.

\begin{figure}
    \centering
    \includegraphics[width=0.364\linewidth]{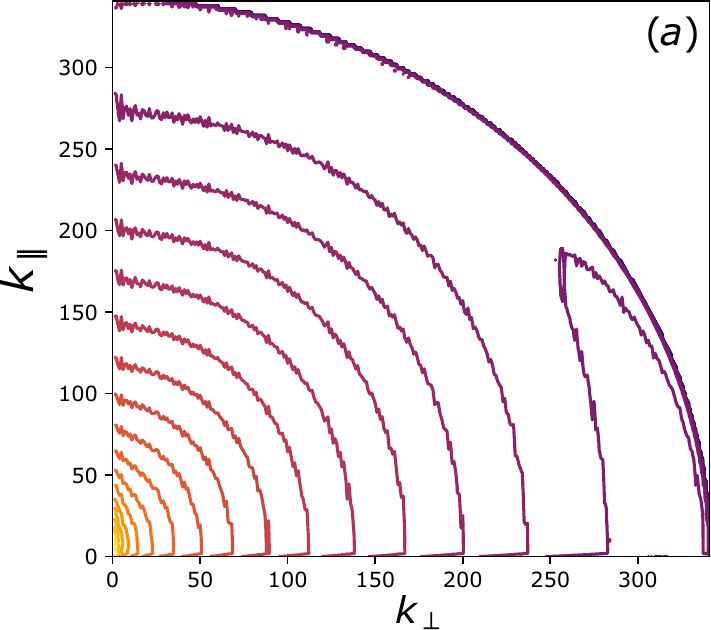} \hspace{.025\linewidth}
    \includegraphics[width=0.42\linewidth]{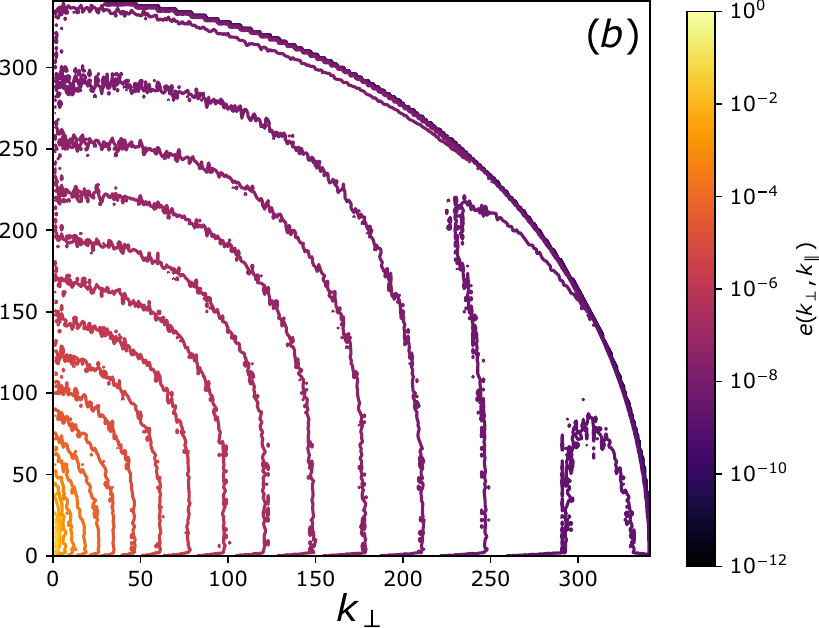}
    \caption{Contour plots for (a) the kinetic energy and (b) unsaturated buoyancy axisymmetric spectra for the warmer simulation ($N_s/N_u = 0.32$). Note the stronger anisotropy in the unsaturated buoyancy field.}
    \label{fig:Fig3}
\end{figure}

The different scaling laws in the energy spectra discussed above, as well as the rendering in Fig.~\ref{fig:Fig1}, provide qualitative information on the flow anisotropy. A more quantitative characterization, however, can be obtained from the two-dimensional kinetic energy spectra. Figure \ref{fig:Fig3} shows the kinetic, $e_K(k_\parallel, k_\perp)$, and unsaturated potential energy spectra $e_{b_u}(k_\parallel, k_\perp)$,  for the warmer case. Note how energy tends to accumulate at larger values of $k_\parallel$ than of $k_\perp$, as in DSST. In particular, the accumulation of energy in modes with $k_\perp \approx 0$ is consistent with the formation of large-scale horizontal structures \cite{Smith_2002}, as those seen in Fig.~\ref{fig:Fig1}. Also, note that the buoyancy field is more anisotropic than the velocity field, as the isocontours of energy tend to be more elongated in the spectrum of that field. At larger wavenumbers, the isocontours of the kinetic energy spectrum become progressively more circular, indicating a recovery of isotropy at small scales. In contrast, the buoyancy spectrum remains noticeably anisotropic across the entire range of scales. A similar behavior is observed for the saturated buoyancy field, as well as the simulation with the cooler set up.

\begin{figure}
    \centering
    \includegraphics[width=.5\linewidth]{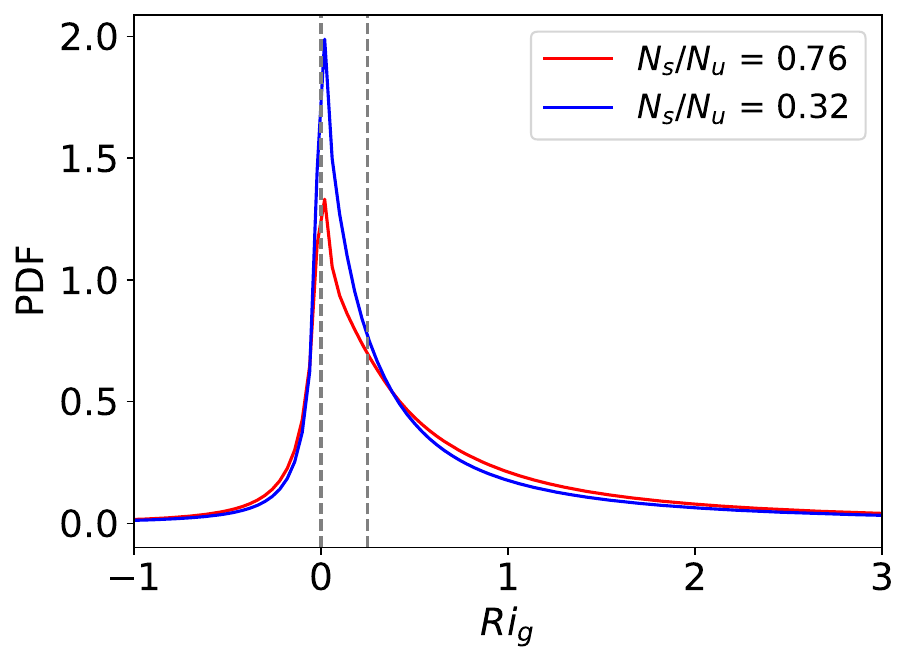}
    \caption{Probability density functions (PDFs) of the local gradient Richardson number, $Ri_g$, for both flow configurations: the cooler case ($N_s/N_u = 0.76$) and the warmer case ($N_s/N_u = 0.32$). As a reference, the characteristic values $Ri_g = 0$ and $Ri_g = 1/4$ are indicated by dashed vertical lines.}
    \label{fig:Fig4}
\end{figure}

The turbulent dynamics of each configuration are shaped by two dominant instability mechanisms, with different relevance depending on
the case. In the cooler, more strongly stratified and less saturated case, the stratification generates regions of intense vertical shear, partially driven by the externally imposed Taylor–Green forcing, which in turn triggers the formation of Kelvin–Helmholtz instabilities. This is consistent with previous studies of DSST under
Taylor–Green forcing, where strong vertical shear has been shown to play a central role in energizing the flow
toward small scales through the formation of intense gradients and shear-induced instabilities~\cite{riley2003dynamics, Sujovolsky2018}. In the warmer case the lesser stratification of the saturated phase combined with the moist dynamics favors this process further, together with the development of local overturning and convective motions. The phase transition can also provide an additional source or sink of energy, as condensation within ascending fluid elements and evaporation within descending fluid elements affect the local buoyancy \cite{Pauluis2000, stevens2005}. We can quantify these effects using a local gradient Richardson number 
\begin{equation}
    Ri_g = \frac{{N_s}^2+\partial_zb_s}{|\partial_z {\bf u}_{\perp}|^2}\Theta_s + \frac{{N_u}^2+\partial_zb_u}{|\partial_z {\bf u}_{\perp}|^2}\Theta_u .
\end{equation}
Figure \ref{fig:Fig4} shows the PDFs of $Ri_g$ for the two fluid configurations. Values of $Ri_g < 1/4$ indicate that shear instabilities can develop, while values of $Ri_g < 0$ indicate local inversions and convective instabilities. Both configurations display a peak close to $Ri_g = 0$, but the warmer case has a stronger peak at $Ri_g \approx 0$, and larger probability density in the range $0 < Ri_g < 1/4$, i.e., a larger fraction of the domain is prone to instabilities. The cooler case, in turn, displays a heavier tail for $Ri_g > 1/4$, consistent with a larger fraction of stably stratified, wave-dominated regions.

This also helps to understand the differences in Fig.~\ref{fig:Fig1}. The field $b_s - b_u$ is proportional to the liquid water content: positive regions have liquid water, negative regions do not. In the cooler simulation, $b_s - b_u$ shows lower positive values, less vertical mixing and a more strongly stratified flow. In the warmer case, $b_s - b_u$ shows larger values, with a larger fraction of saturated fluid elements, and more unstable regions can be identified. As we will see, these differences have an impact on the dynamics of particles.

\begin{figure}
    \centering
        \includegraphics[width=0.49\linewidth]{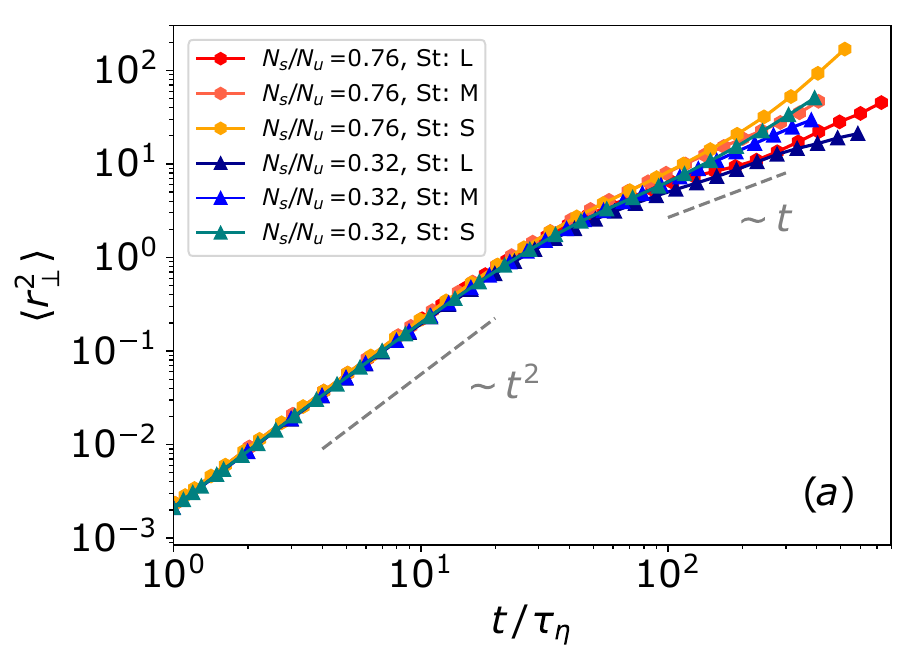}
        \includegraphics[width=0.49\linewidth]{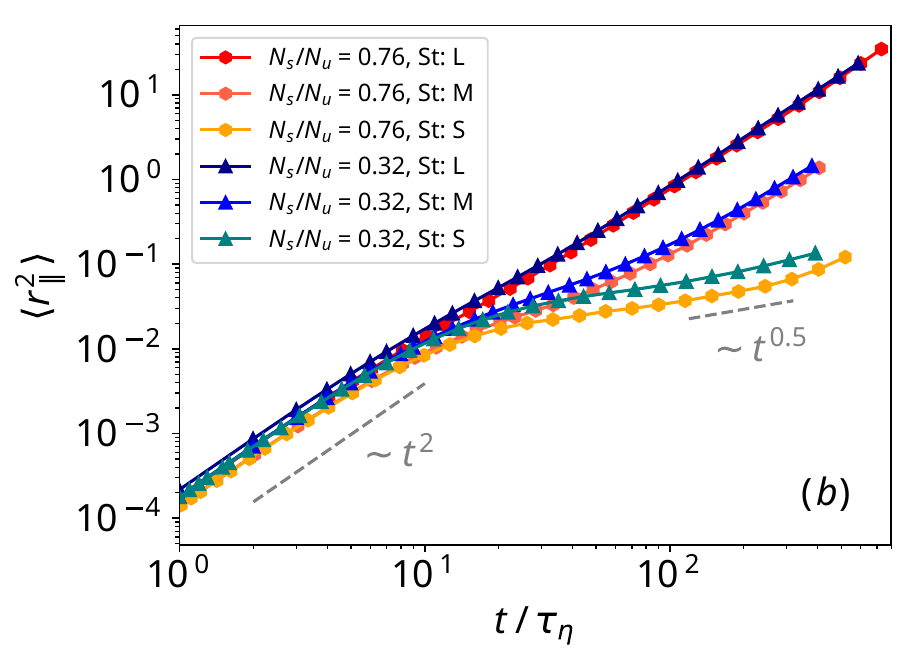}
    \caption{Mean square (a) perpendicular and (b) parallel displacement for all particles (labeled as small, S, medium, M, and large, L, for increasing $\textrm{St}$), in cooler ($N_s/N_u = 0.76$) and warmer ($N_s/N_u = 0.32$) conditions. In (a) smaller particles displace more in the perpendicular
    direction, as their lower inertia allows them to follow horizontal winds. Ballistic scaling, $\sim t^2$, and diffusive scaling, $\sim t$, are indicated as references. 
    In (b) gravity drives large particles into ballistic motion at all times. Ballistic and $\sim t^{1/2}$ scaling are shown as references.}
    \label{fig:Fig5}
\end{figure}

\begin{figure}
\includegraphics[width=.49\linewidth]{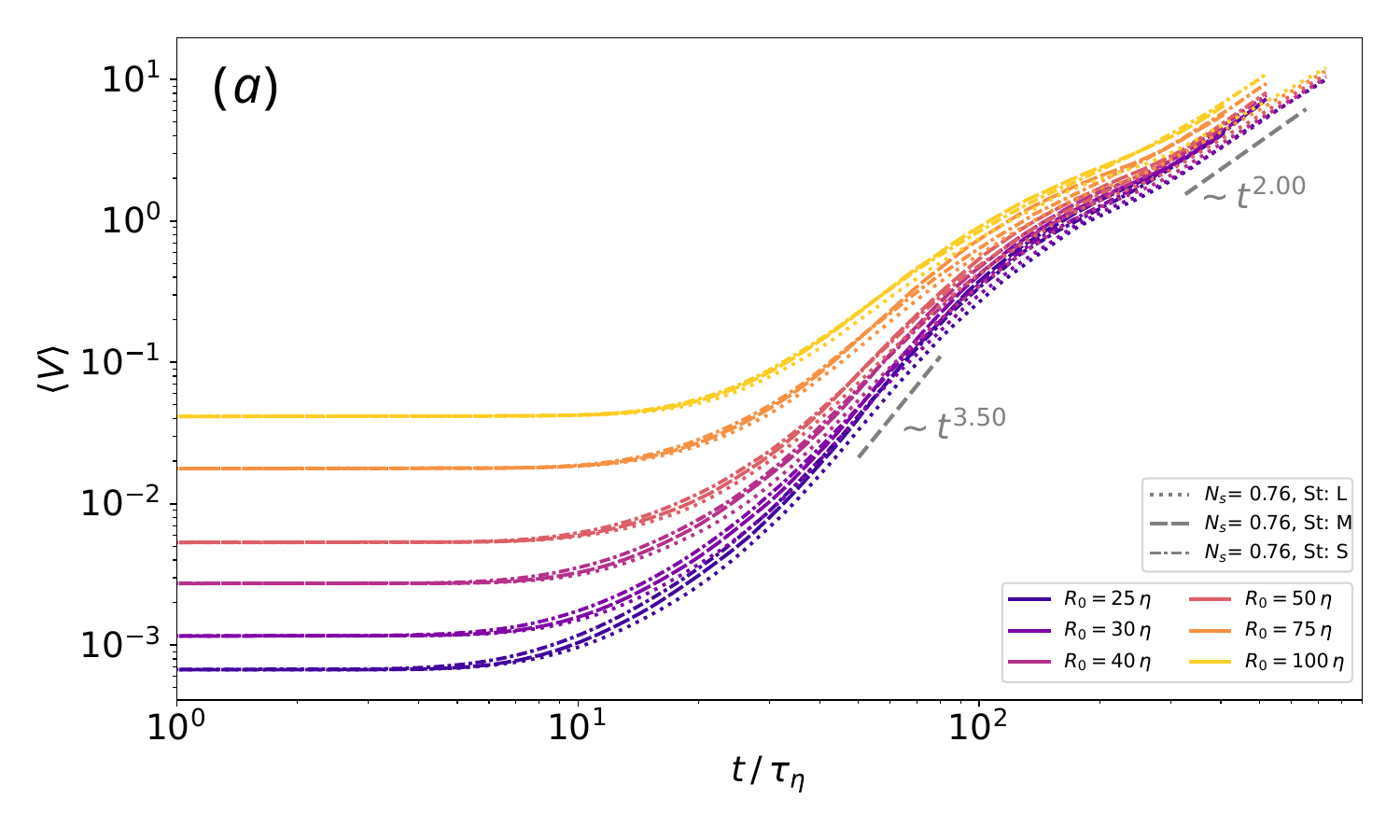}
\includegraphics[width=.49\linewidth]{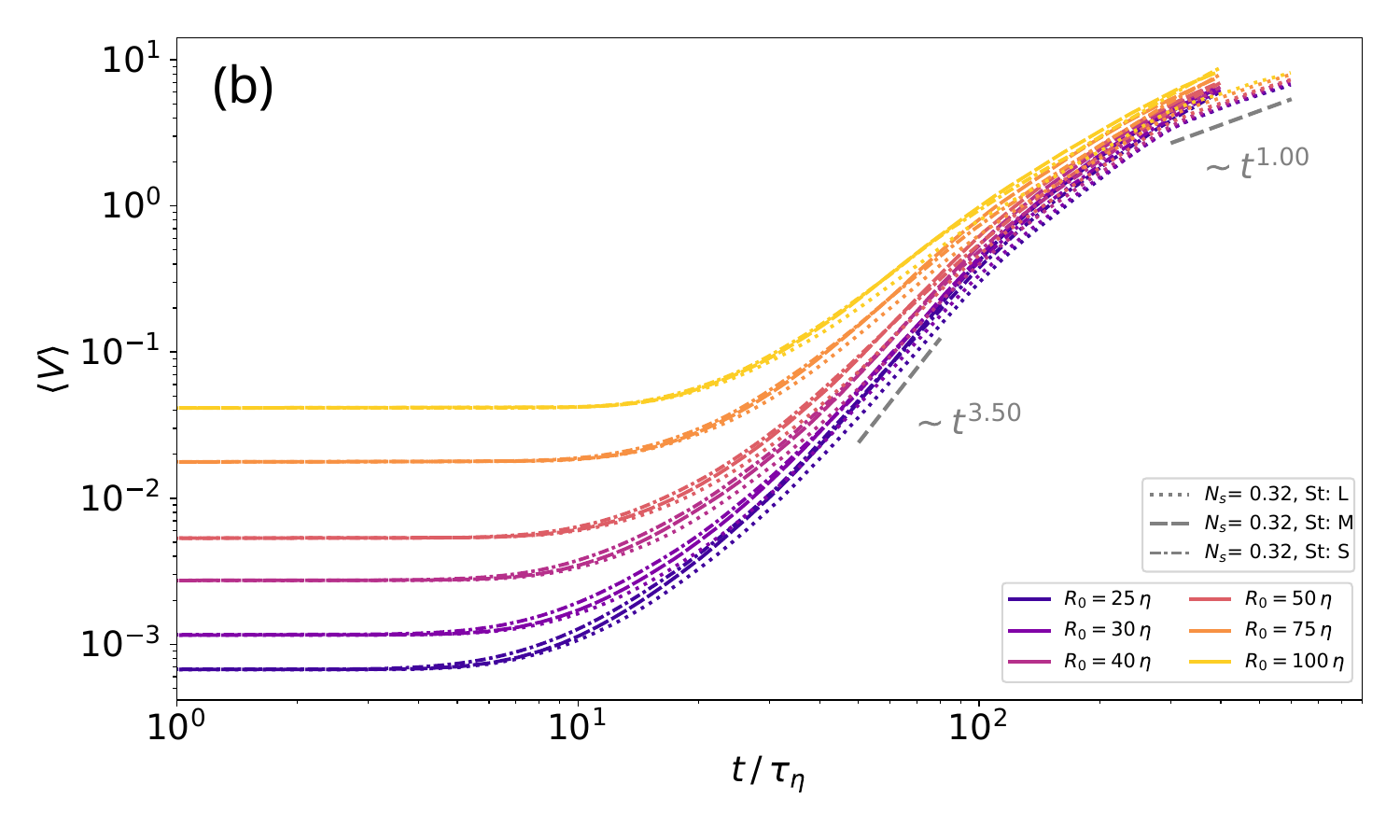}
\caption{Mean volume formed by four particles (a
    tetrad) as a function of time, for various St (small, medium and large particles) and initial separations from the center, in the (a) cooler, and (b) warmer cases.}
\label{fig:Fig6}
\end{figure}

\subsection{Particle dynamics and transport}

Understanding the spatial transport of particles is the first step towards characterizing their spatial distribution. In DSST, particle transport for many different kind of particles has been considered in detail \cite{vanAartrijk2008, van_Aartrijk_2010, Sozza_2018, Sujovolsky_2018b, Reartes_2023}. Small particles tend to be confined in the vertical direction promoting clustering, with strong horizontal transport and weak vertical mixing, while large particles settle breaking the vertical confinement. We start by looking at the mean square displacement of single particles, as shown in Fig.~\ref{fig:Fig5}. The figure shows the particles' mean square displacement (MSD) in the perpendicular and parallel directions with respect to gravity (here $t_0 = 0$, $\texttt{x}_{p\perp}=(x,y)_p$, and $\texttt{x}_{p\parallel}=z_p$),
\begin{equation}
    \langle \texttt{r}_\perp^2 \rangle = \langle [\texttt{x}_{p\perp}(t)- \texttt{x}_{p\perp}(t_0)]^2\rangle, \quad
    \langle \texttt{r}_\parallel^2 \rangle = \langle [\texttt{x}_{p\parallel}(t)- \texttt{x}_{p\parallel}(t_0)]^2\rangle .
\end{equation}

In the perpendicular direction, small particles disperse more, since their lower inertia lets them follow fluid
fluctuations and exploit stratification-induced preferential horizontal motion; all sets start with a ballistic regime $\sim t^2$, and while larger particles transition to a diffusive regime $\sim t$ at long times, small particles in the cooler case recover a $\sim t^2$ behavior after a transient as they are transported almost ballistically by horizontal winds as in DSST \cite{van_Aartrijk_2010, Sujovolsky_2018b}. In the parallel direction the trend is the opposite: all sets start with ballistic behavior, but smaller particles transition to subdiffusive scaling $\sim t^{1/2}$ (as a result of particles being constrained vertically by stratification \cite{van_Aartrijk_2010, Sujovolsky_2018b}), while larger particles fall and escape this confinement, resulting in $\sim t^2$ scaling. The behavior of $\langle \texttt{r}_\parallel^2(t) \rangle$ then gives a first hint at the role of gravity.

To go beyond single-particle statistics and probe multi-particle dynamics, we consider tetrads \cite{Chertkov1999}, groups of four particles which allow us to measure how particles move apart relative to each other as time evolves. Tetrads were studied for DSST in \cite{vanAartrijk2008}. We define \cite{Chertkov1999},
\begin{align}
\mathbf{r}_0 &= \frac{\mathbf{x}_{p,1}+\mathbf{x}_{p,2}+\mathbf{x}_{p,3}+\mathbf{x}_{p,4}}{2}, \label{eq:r0}\\
\mathbf{r}_1 &= \frac{\mathbf{x}_{p,2}-\mathbf{x}_{p,1}}{\sqrt{2}}, \label{eq:r1}\\
\mathbf{r}_2 &= \frac{2\mathbf{x}_{p,3}-\mathbf{x}_{p,2}-\mathbf{x}_{p,1}}{\sqrt{6}}, \label{eq:r2}\\
\mathbf{r}_3 &= \frac{3\mathbf{x}_{p,4}-\mathbf{x}_{p,3}-\mathbf{x}_{p,2}-\mathbf{x}_{p,1}}{\sqrt{12}}, \label{eq:r3}
\end{align}
where $\mathbf{x}_{p,i}$ are the four particle positions, located at the vertices of a regular tetrahedron. For each particle set and fluid simulation, we consider groups of four particles with initial vertex-to-center distances $R_0 = 25\eta,\,30\eta,\,40\eta,\,50\eta,\,75\eta$ and
$100\eta$, with $2\times10^4$ tetrads per case, and track the volume $V = |\det(\mathbf{r}_1, \mathbf{r}_2, \mathbf{r}_3)|$ over time, where $(\mathbf{r}_1, \mathbf{r}_2, \mathbf{r}_3)$ is the matrix built with $\mathbf{r}_1,\mathbf{r}_2,\mathbf{r}_3$ ordered in columns ($\mathbf{r}_0$ is the center of mass of the tetrahedron, and does not contribute to the volume).

\begin{figure} 
        \centering
        \includegraphics[width=\linewidth]{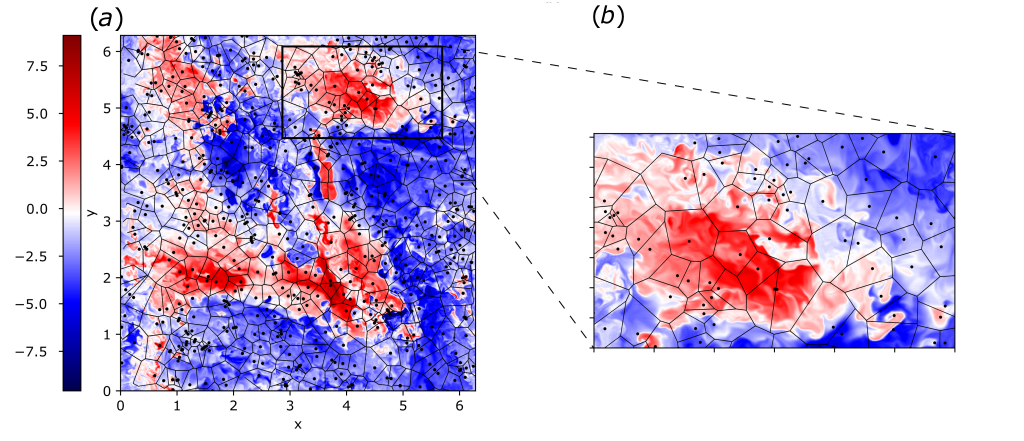}
    \caption{Spatial distribution of the $b_s - b_u$ field for the $N_s/N_u = 0.76$ simulation in the $xy$-plane for $z/L_0=$1.57, in colors, with some particles shown as dots and the cells indicating their Vorono\"{\i} volumes. Panel (a) shows the entire plane, and (b) shows a zoom into a smaller subregion displaying an interface.}
    \label{fig:Fig7}
\end{figure}

The time evolution of the volumes, averaged over all particle groups with the same initial $R_0$, is shown for all $\mathrm{St}$ and $N_s/N_u$ in Fig.~\ref{fig:Fig6}. In the cooler case, which behaves more similarly to DSST (see \cite{vanAartrijk2008, van_Aartrijk_2010}), we observe a $\sim t^{7/2}$ scaling followed by a $\sim t^{2}$ scaling, almost independent of $\mathrm{St}$. Larger initial volumes retain their initial size for longer. 
In the warmer case, smaller particles separate faster (i.e., at earlier times). At intermediate times the mean volumes still grow as 
$\sim t^{7/2}$ in both cases, but $V \sim t$ at late times in the warmer case, and as $\sim t^2$ in the cooler case. 
These exponents can be understood in simple terms by writing the tetrad volume as $V \sim A_\perp h$, where $A_\perp$ is the horizontal area spanned by the tetrad and $h$ its vertical extent. In HIT, Richardson scaling in all directions gives $A_\perp \sim t^3$ and $h \sim t^{3/2}$, and thus $V \sim t^{9/2}$ \cite{Chertkov1999}. The $t^{7/2}$ growth observed at intermediate times is compatible with Richardson-like growth of horizontal separations, $A_\perp \sim t^3$, while vertical separations grow at most diffusively, $h \sim t^{1/2}$, indicating that stratification hinders vertical relative dispersion even at inertial-range scales (compare with the DSST case in \cite{vanAartrijk2008}). At late times separations are comparable to the largest scales of the flow, particles in a tetrad move independently, and the growth of $V$ follows from the single-particle displacements in Fig.~\ref{fig:Fig5}. In the cooler case, light particles that remain vertically confined are advected almost ballistically by the horizontal winds, so that $A_\perp \sim t^2$ with $h$ approximately constant, resulting in $V \sim t^2$. In the warmer case a larger fraction of the domain is unstable (see Fig.~\ref{fig:Fig4}), horizontal winds are less coherent, and horizontal displacements of light particles are diffusive, $A_\perp \sim t$, giving $V \sim t$ as for two-dimensional Brownian motion. For the heavier particles, which settle across the layers and are thus not vertically confined, $h$ can also grow at late times, which results in a faster growth of the volume. This is consistent with the single-particle statistics in Fig.~\ref{fig:Fig5}, where small particles display ballistic horizontal displacements in the cooler case and diffusive ones in the warmer case, and only the particles with small St remain confined in the vertical direction.
These results indicate that moisture  affects the horizontal dispersion of the velocity field sampled by the particles; we will discuss this in more detail in the next section, when considering particle clustering.

\begin{figure}
    \centering
    \includegraphics[width=.48\linewidth]{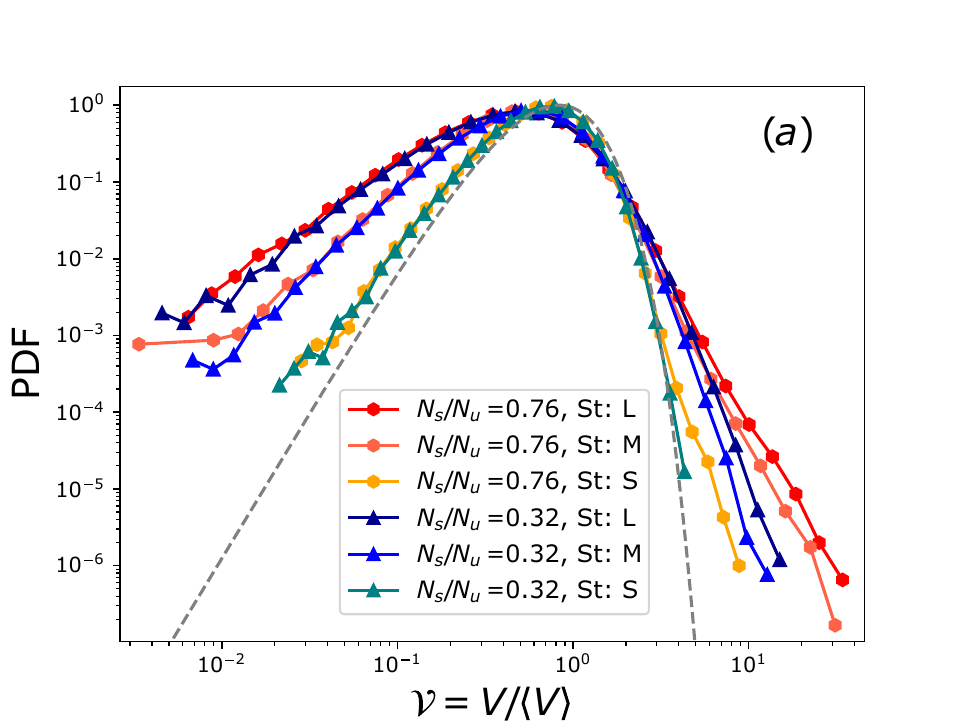}
    \includegraphics[width=.48\linewidth]{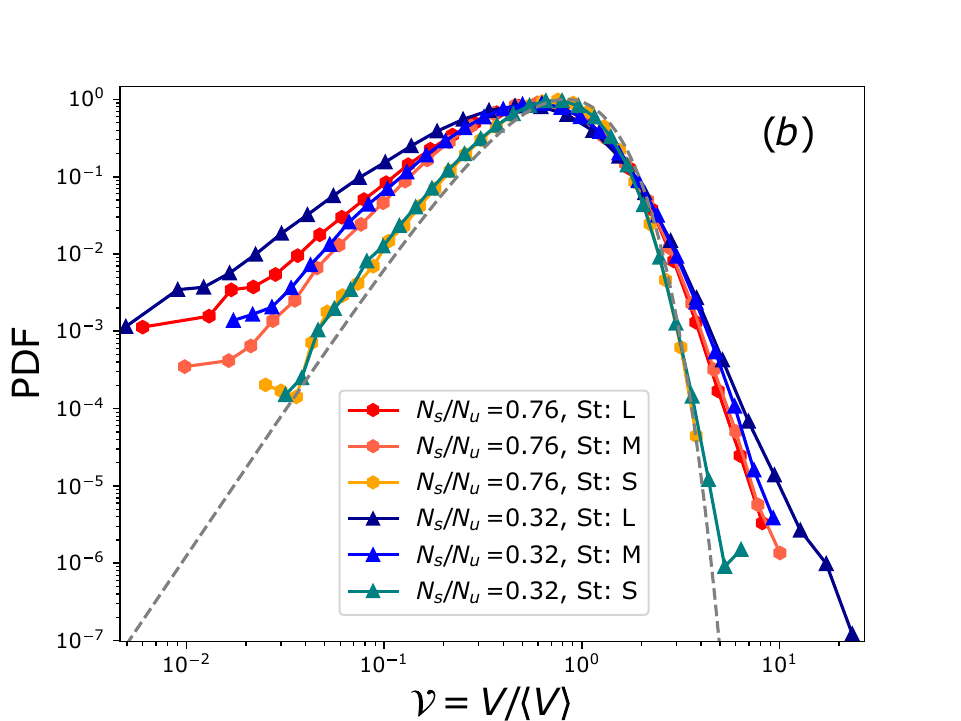}
    \caption{PDFs of normalized Voronoï volumes, $\mathcal{V} = V/\langle V \rangle$, in simulations with
    $N_s/N_u =$ $0.76$  and $0.32$, and different St. The dashed line indicates the volume distribution generated by a RPP. (a) Early times, and (b) late times. Large particles take longer times to converge to a stationary distribution.}
    \label{fig:Fig8}
\end{figure}

\begin{figure}
    \centering
    \includegraphics[width=.55\textwidth]{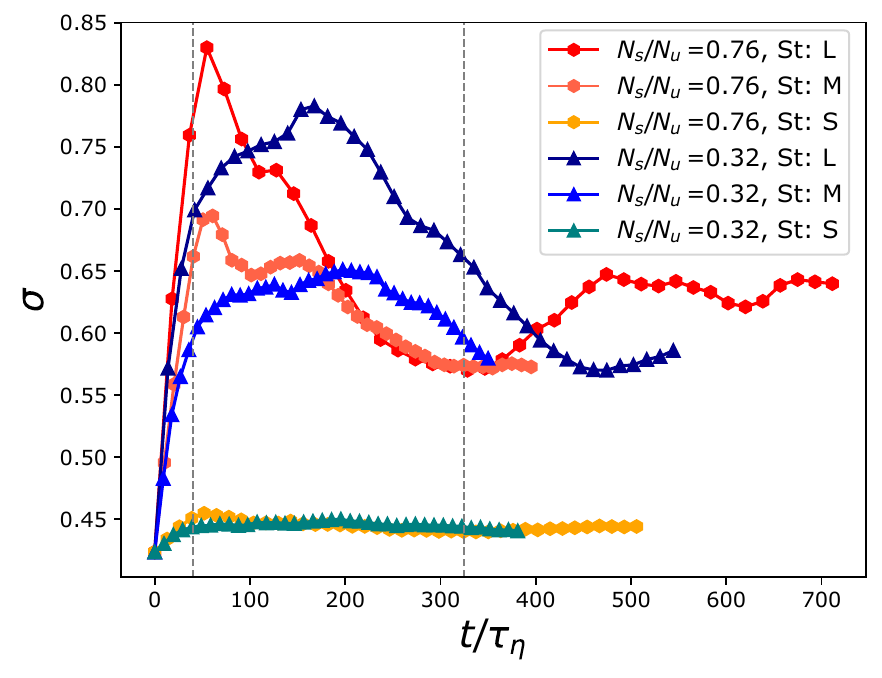}
    \caption{Width of PDFs of normalized Voronoï volumes, $\sigma$, for all runs
    as in Fig.~\ref{fig:Fig8}. The dashed lines show the times used in Fig.~\ref{fig:Fig8}.
    Medium and large particles have a longer transient. The maximum of $\sigma$ during the transient is faster in the cooler simulation. Fluctuations also seem to be larger for larger particles.}
    \label{fig:Fig9}
\end{figure}

\subsection{Preferential concentration and clustering}

\begin{figure*}
    \centering
    \includegraphics[width=.46\linewidth]{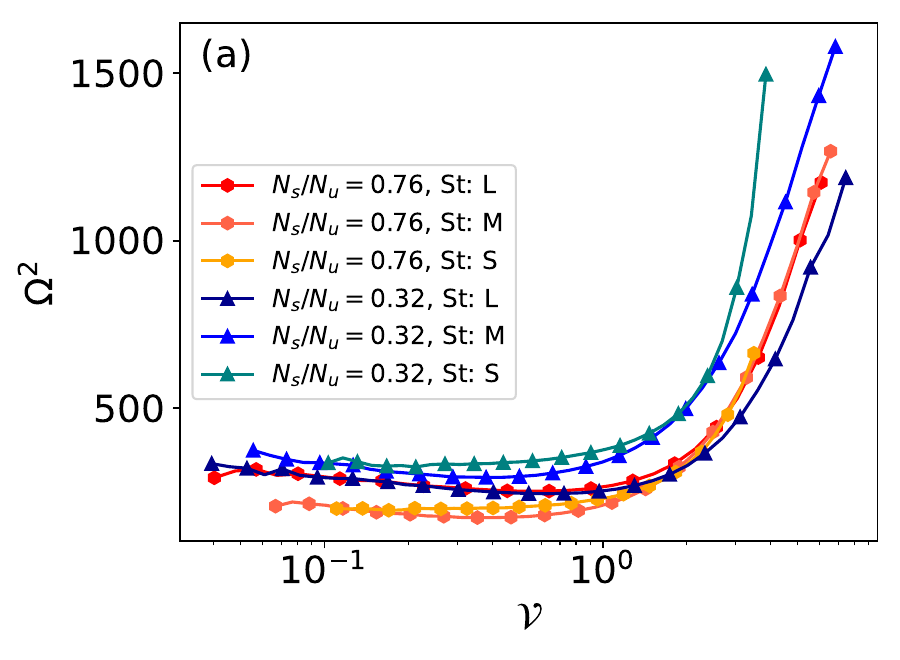}
    \includegraphics[width=.46\linewidth]{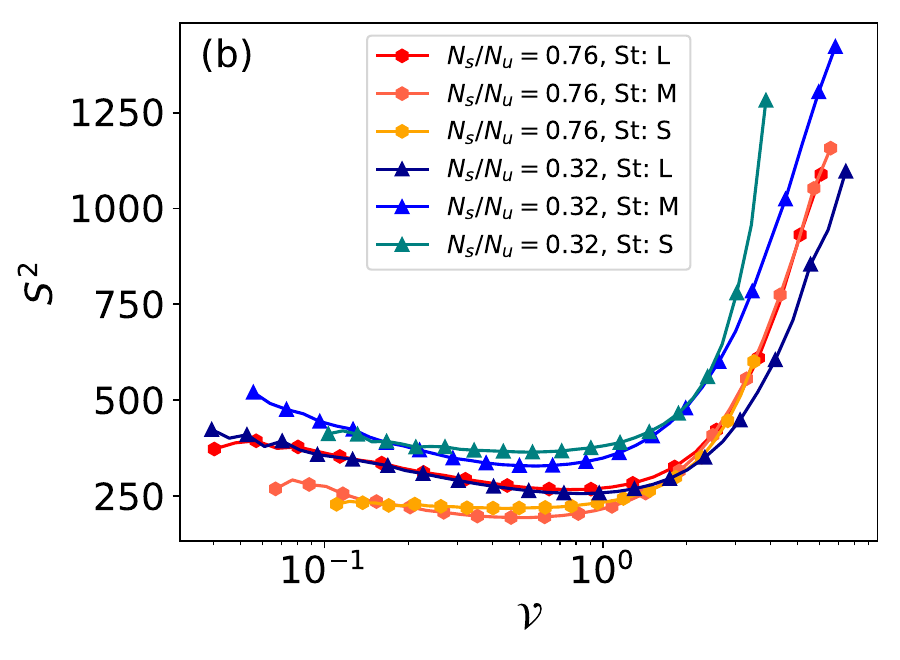}
    \includegraphics[width=.45\linewidth]{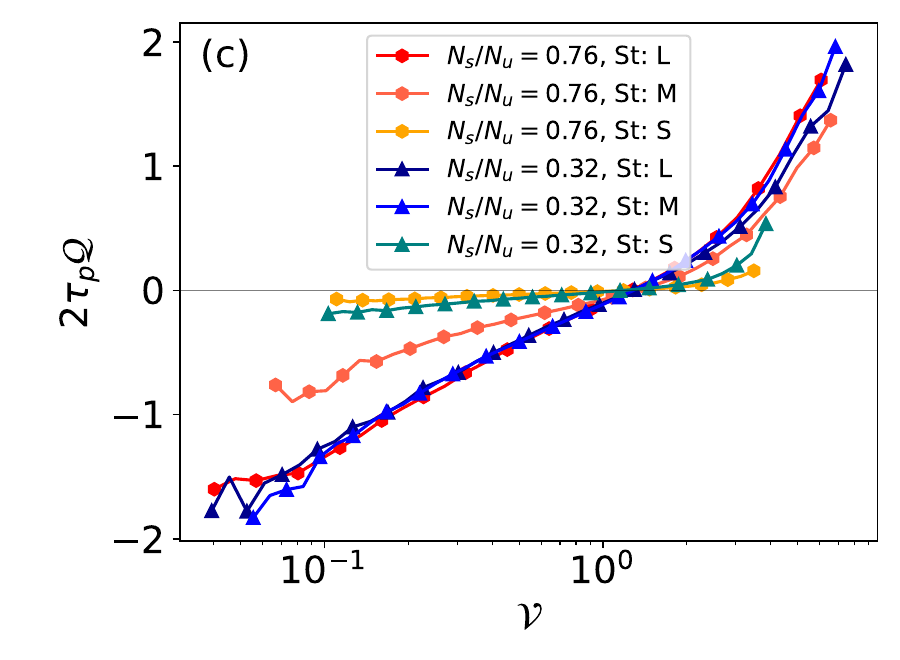}
    \includegraphics[width=.46\linewidth]{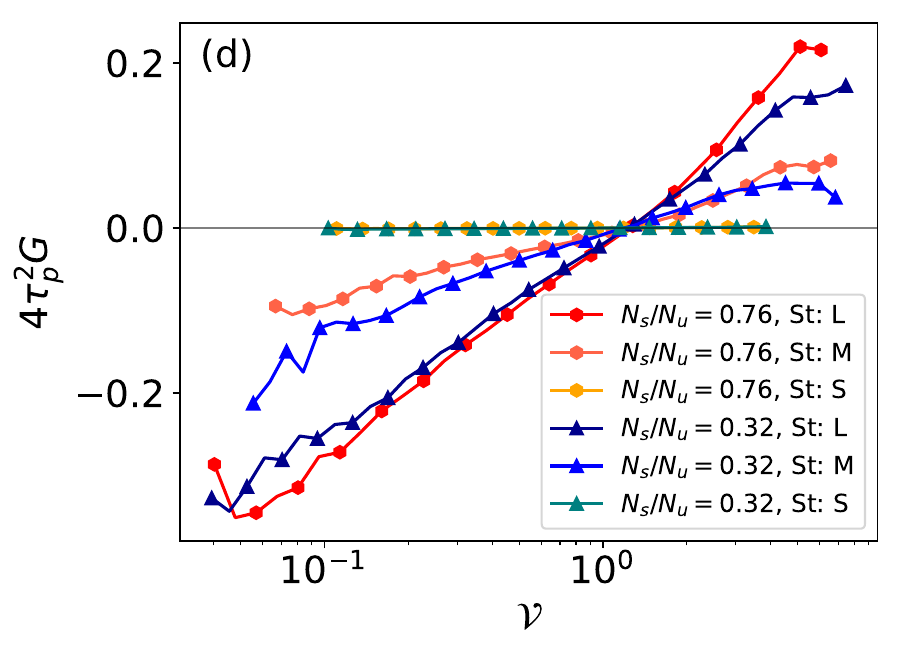}
    \caption{(a) Mean squared rotation rate conditioned on the normalized Voronoï volume for all simulations and particles. (b) Same for the mean squared strain rate. (c) First order contribution to $\boldsymbol{\nabla}\cdot{\bf v}$, $2\tau_p \mathcal{Q}$, as a function of $\mathcal{V}$. (d) Second-order explicit buoyancy contribution $4\tau_p^2 G$ as a function of $\mathcal{V}$, see Eq.~\eqref{eq:divv_expanded}.}
    \label{fig:Fig10}
\end{figure*}

Preferential concentration of one-way coupled inertial particles is classically
understood as a kinematic effect:
to leading order in $\mathrm{St}$ (for $\mathrm{St}<1$), the
divergence of the particle velocity field is controlled purely by the local strain
and vorticity of the carrier flow, $\boldsymbol{\nabla} \cdot \mathbf{v} = - \tau_p(S^2 - \Omega^2)$,
or equivalently, proportional to the second invariant
$\mathcal{Q} = (\Omega^2 - S^2)/2$ \cite{Falkovich_2001}. Here
$\Omega^2 = \Omega_{ij} \Omega_{ij}$ is the square of the rotation-rate tensor
$\Omega_{ij}=(\partial_i u_j - \partial_j u_i)/2$, $S^2 = S_{ij} S_{ij}$ is the
square of the strain-rate tensor $S_{ij}=(\partial_i u_j + \partial_j u_i)/2$, and
$\mathbf{v}$ is the particle velocity field. To first order in
$\tau_p$, moisture buoyancy does not
enter the clustering mechanism explicitly: particles with
$\mathrm{St}<1$ are centrifuged out of vortical regions, and
concentrate in strain-dominated ones. As a result, in moist, stratified flows,
moisture and stratification can only act indirectly at this order: they reshape
$S$ and $\Omega$ through their effect on the flow anisotropy (as seen in the
previous sections, see also \cite{Sujovolsky_2020} for a study of $\mathcal{Q}$ in
DSST), rather than entering the clustering mechanism itself.
However, at the next order, a small-$\tau_p$ expansion yields (see
Appendix~\ref{app:expansion})
\begin{equation}
    (\nabla\cdot\mathbf{v})_\textrm{buoy}
    = -\tau_p(S^2-\Omega^2)
    + 4 \tau_p^2 (S_{zj}+\Omega_{zj})\,\partial_j b
    + \mathcal{O}(\tau_p^3),
\label{eq:divv_expanded}
\end{equation}
where the subscript indicates that, at second order, we retain
only the explicit and local buoyancy contribution; the remaining $\mathcal{O}(\tau_p^2)$
terms are given in Eq.~\eqref{eq:app_full} of Appendix~\ref{app:expansion}. The second term couples the vertical
derivatives of the velocity, $S_{zj}+\Omega_{zj}=\partial_z u_j$,
explicitly to the spatial gradients of the total buoyancy field
$b=b_u\Theta_u + b_s\Theta_s$; in the following we denote this coupling by
$G \equiv (S_{zj}+\Omega_{zj})\,\partial_j b = (\partial_z\mathbf{u}\cdot\boldsymbol{\nabla})b$.
Gradients of this field change abruptly in regions in which $b_s - b_u$ changes sign, as those regions
change (continuously, but with discontinuous derivative) from being
dominated by the unsaturated buoyancy to being dominated by the buoyancy of the
saturated phase. We can also expect this correction, as well as other $\mathcal{O}(\tau_p^2)$ terms,  to be more relevant as
$\tau_p$ increases, i.e., for medium and large particles.
In the following we try to separate
clustering inherited from the classical strain/vorticity mechanism, from clustering driven by moist structures of the flow. To this end we need first to quantify clustering.

\begin{figure*} 
    \includegraphics[width=\linewidth]{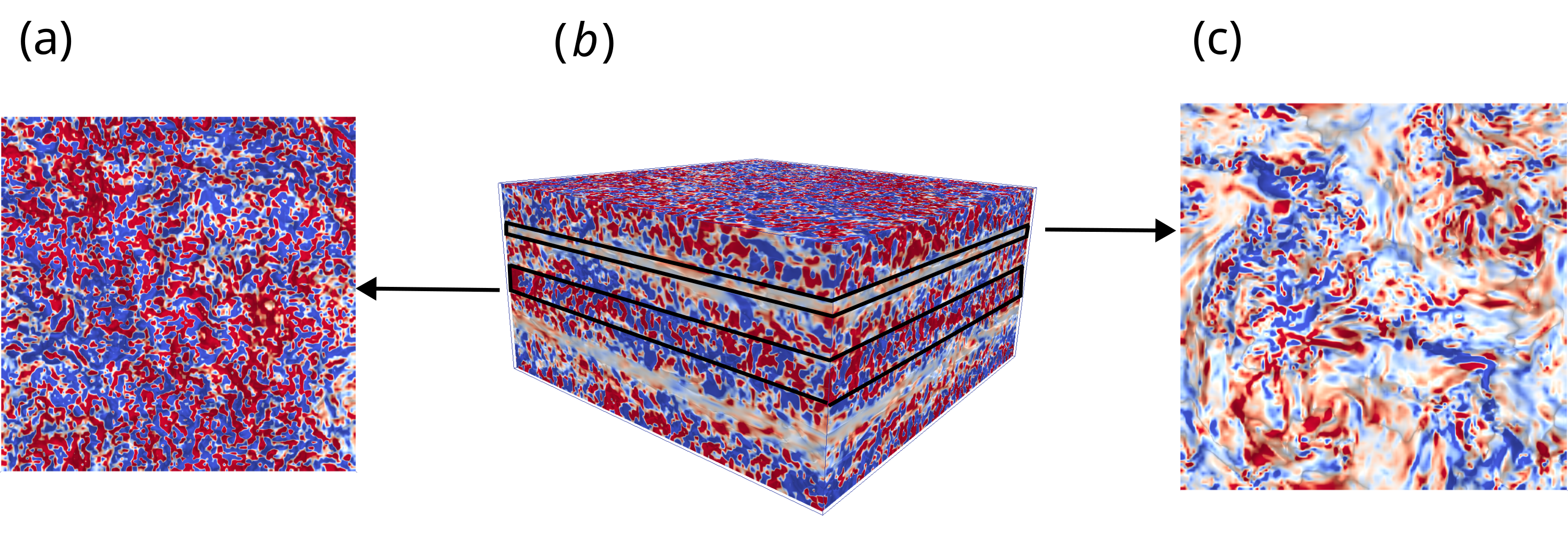}
    \caption{Spatial distribution of $\omega_z$ for the $N_s/N_u = 0.76$ simulation (b).
    Two distinct behaviors can be observed depending on the region, separated by horizontal layers.
    Panel (a) shows a turbulent region, having stronger gradients and values of the field, corresponding to a region dominated
    by turbulence, while (c) shows smaller values of the field with weaker turbulence in different zones,
    corresponding to a region dominated by gravity waves.}
        \label{fig:Fig11}
\end{figure*}

\begin{figure}
\centering
\includegraphics[width=.45\linewidth]{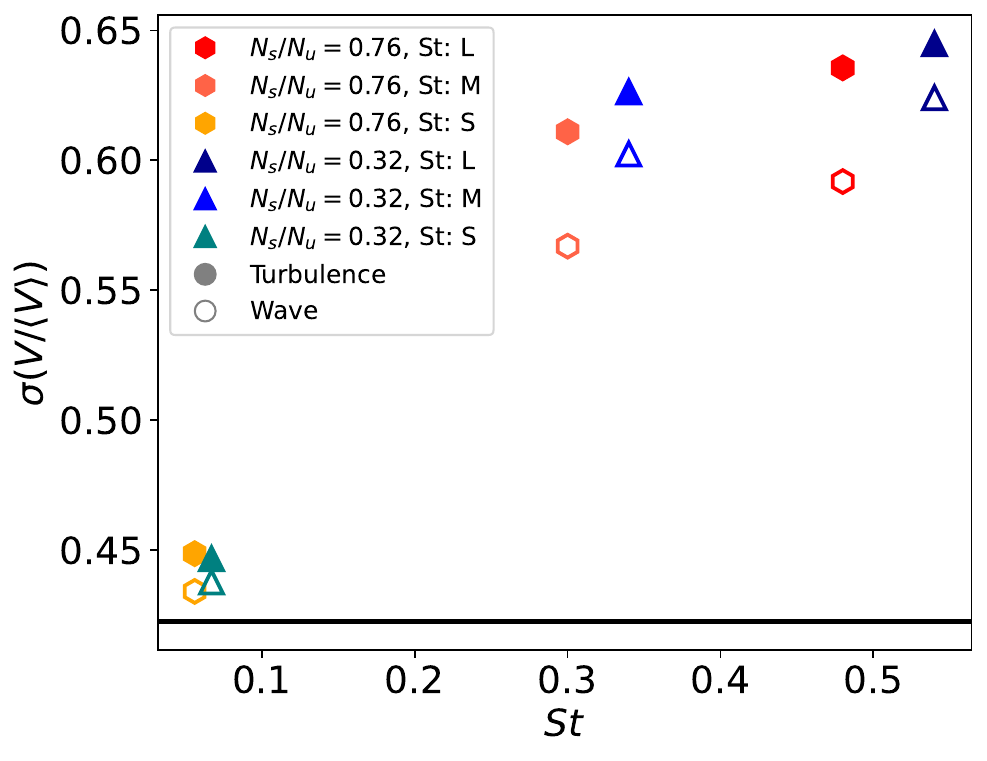}
\caption{Width of the PDFs of normalized Voronoï volumes, $\sigma(V/\langle V\rangle)$, as a function of $\mathrm{St}$, for the same runs and times as in Fig.~\ref{fig:Fig13}, computed separately in turbulence-dominated (filled symbols) and wave-dominated (open symbols) regions. The horizontal black line indicates the value for a RPP. Medium and large particles cluster more strongly in turbulence-dominated regions, where inertial clustering is most efficient. The reduction in the wave-dominated regions is larger in the cooler, more strongly stratified case than in the warmer one. Even so, $\sigma$ in wave-dominated regions remains well above the random value, indicating that clustering persists there.}
\label{fig:Fig12}
\end{figure}

\begin{figure*}
\includegraphics[width=.46\linewidth]{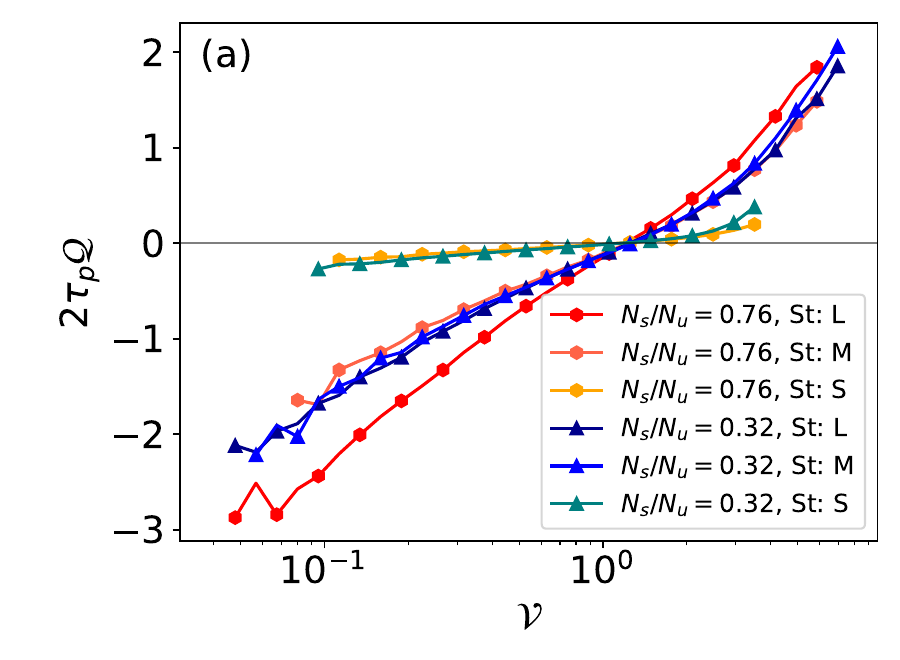}
\includegraphics[width=.46\linewidth]{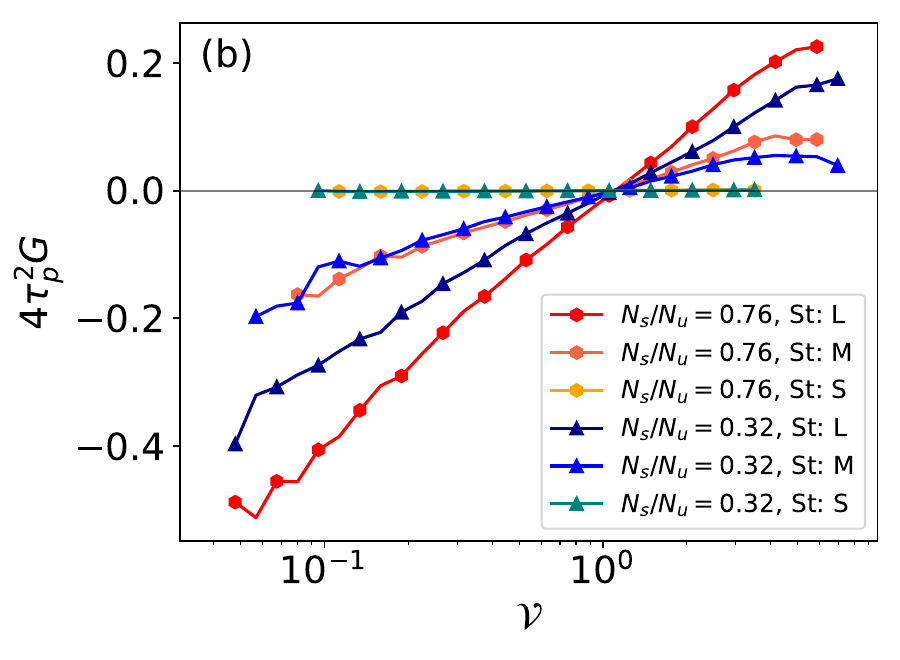}
\includegraphics[width=.46\linewidth]{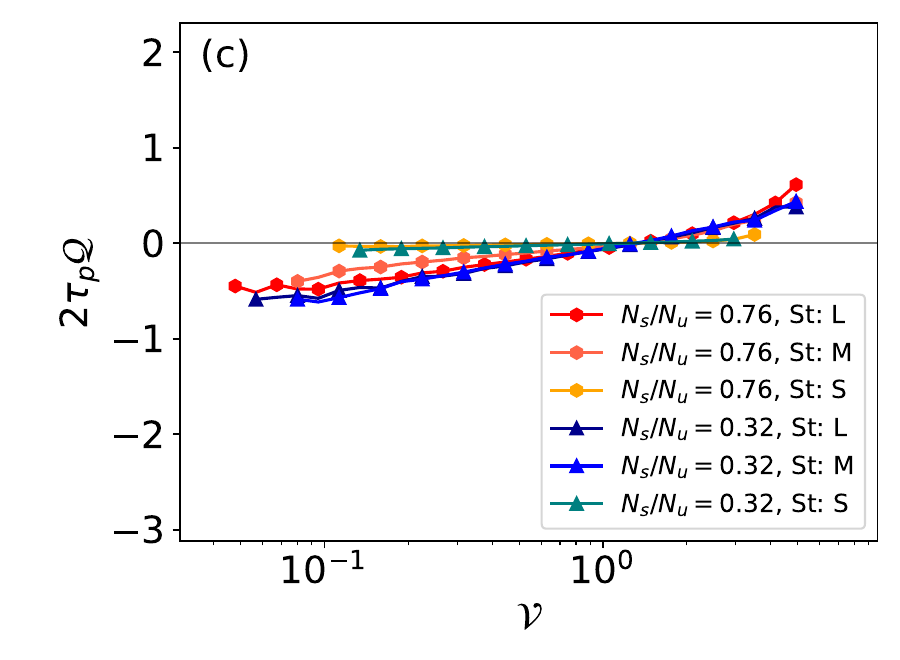}
\includegraphics[width=.46\linewidth]{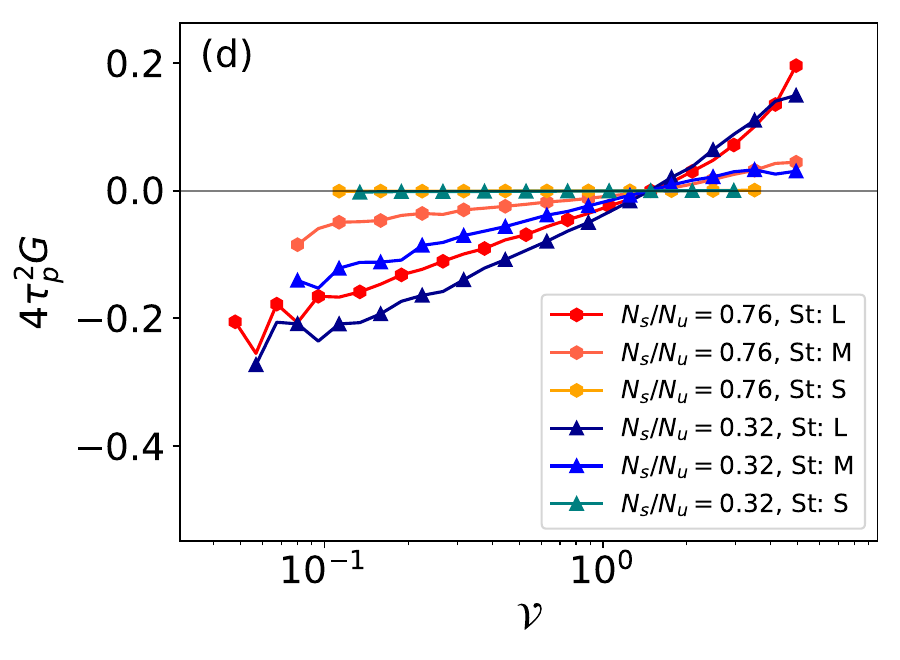}
\caption{First-order ($2\tau_p\mathcal{Q}$) and second-order buoyancy ($4\tau_p^2 G$) contributions to the particle velocity divergence as a function of the normalized Voronoï volume, for all particle sets in the simulations with $N_s/N_u = 0.76$ and $0.32$, conditioned on regions dominated by turbulence, (a) and (b), or by gravity waves, (c) and (d). In turbulence-dominated regions the behavior is similar to that of the full domain (Fig.~\ref{fig:Fig10}): the first-order term is larger than the buoyancy correction. In wave-dominated regions, both contributions are of comparable magnitude.}
\label{fig:Fig13}
\end{figure*}

To study the preferential accumulation of particles, one of the fundamental tools are Voronoï diagrams or
tessellations. Its use in studying the accumulation of inertial particles in fluid flows was demonstrated by
Monchaux et al.~\cite{Monchaux2010} (see also \cite{Obligado2014, Manish2018}). We performed 3D Voronoï tessellations to identify particle clustering
through volume distributions, and by averaging the different mean fields within each Voronoï volume, we assessed
whether these influence particle accumulation, as can be seen in Fig.~\ref{fig:Fig7} with the $b_s - b_u$
field as an illustration. To determine whether preferential accumulation is present, we compare the standard deviation of the observed Voronoï volumes
($\sigma_\mathcal{V}$) with that of a Random Poisson Process (RPP), $\sigma_{RPP}$~\cite{Ferenc2007}, with clustering
occurring when $\sigma_\mathcal{V} > \sigma_{RPP}$. 

Figure \ref{fig:Fig8} shows the PDF of normalized Voronoï volumes for both fluid configurations ($N_s/N_u = 0.76$ and $0.32$) and all St. At early times, clustering is stronger for
larger St, with little dependence on the flow configuration. At late times, however, the behavior of the particles in the two fluid configurations is different: 
Small particles behave as at early times, with little or no clustering, as can be expected from their smaller $\tau_p$ and inertia. 
Large particles approach the behavior of medium particles, with their level of clustering decreasing, but with a small separation between the warm and cool fluid cases. Note that clustering is not completely stationary, but this provides a first hint that the fluid configuration, and not only St, affects clustering.

This change in behavior can be tracked over time in Fig.~\ref{fig:Fig9}, where $\sigma_\mathcal{V}$
exhibits two distinct effects depending on St and $N_s/N_u$. All particles are distributed randomly and homogeneously in space at $t=0$, and therefore $\sigma_\mathcal{V}$ is close at that time to that of an RPP. There is a transient in which $\sigma_\mathcal{V}$ grows as clusters form. For medium and large particles, $\sigma_\mathcal{V}$ overshoots, developing a strong peak. This peak is stronger for larger St, but it is also affected by moisture. The less saturated (cooler or drier) configurations develop a more localized and stronger peak, while the more saturated (warmer) configurations display a less localized peak (i.e., weaker clustering during the transient, relative to the drier case) which also takes place at later times. After that $\sigma_\mathcal{V}$ decreases and fluctuates in time. For the following analyses we use data from the latest available times of the simulations, averaging over several outputs.

Studies on inertial particles have shown that inertia, at least for small $\tau_p$, ejects particles from regions of high vorticity and concentrates them in regions of high strain \cite{Squires1991}, through the leading-order mechanism described above.
Figure \ref{fig:Fig10} confirms this classical picture on average: smaller Voronoï volumes correspond to regions of lower
vorticity ($\Omega^2$) averaged over the Voronoï cell. Strain ($S^2$) increases slightly for small Voronoï volumes, albeit it is larger at large volumes. However, the mean of
$\mathcal{Q} = (\Omega^2 - S^2)/2$ conditioned to the Voronoï volumes confirms that below-average volumes sit in strain-dominated regions while
above-average volumes sit in vorticity-dominated ones, more markedly so for large particles. Note that the change in sign of $\mathcal{Q}$ takes place at $\mathcal{V}=1$, i.e., the change in behavior is associated with particle volumes smaller or larger than the mean. Moreover, $G$ also correlates with $\mathcal{V}$ and changes sign at $\mathcal{V}=1$, indicating that voids and clusters are affected by buoyancy. The contribution of the local term in the buoyancy is up to $20\%$ of the contribution of the first order rotation and strain term, and is such that voids preferentially sit in regions where vertical velocity gradients are aligned with strong buoyancy gradients. This is also consistent with
the sign of the correction in Eq.~\eqref{eq:divv_expanded}: $G>0$ increases $\boldsymbol{\nabla}\cdot\mathbf{v}$, depleting particles locally (the sign of the net buoyancy contribution can however change when the pressure Hessian is included, see Appendix \ref{app:expansion}).
As this direct correlation with the buoyancy field is not predicted by the first order mechanism, the correlation is consistent with second order corrections. 
Note that $G$ and $\mathcal{Q}$ may themselves be correlated, so this correlation alone does not establish an independent contribution of $G$.
Also, as discussed in Appendix \ref{app:expansion}, other terms implicit in the buoyancy gradient can also affect $\boldsymbol{\nabla} \cdot {\bf v}$; the main aim of this analysis is to show that their contribution is not negligible, and that the moisture structure of the flow can directly imprint itself on the
clustering pattern of the particles.

There is another effect that impacts clustering, associated with the layered structure of stably stratified turbulence, and with moisture in particular in our case. The geometry of the Taylor--Green flow makes this effect more evident, and easier to quantify. The spatial distribution of $\omega_z$ is shown in Fig.~\ref{fig:Fig11}; it exhibits two distinct behaviors
depending on the region, separated by horizontal layers: two regions dominated by turbulence, with stronger
gradients and larger field values, and two smaller regions of weaker field values and reduced turbulence, located at the interfaces between liquid water and vapor, which occur at specific heights a result of the Taylor--Green geometry. These wave-dominated interfacial regions are precisely where the
moisture-driven clustering identified above is expected to compete with the classical inertial
mechanism. There, $G$ can be
locally large even where $\mathcal{Q}$ is weak. It is important to also note that in these interfaces between stronger and weaker turbulence another effect can impact clustering: the process of turbophoresis \cite{Bec}, which drives particles from strong to weak turbulence. Finally, especially for medium and large particles, we need to keep in mind that particles settle, albeit slowly, through the domain, crossing these layers in $\approx 60 \tau_\eta$ (large) to $\approx 190 \tau_\eta$ (medium particles), shorter than the times in Fig.~\ref{fig:Fig9}. Some clusters found in one layer may thus have partially formed in a neighboring one.

To quantify the roles of $\mathcal{Q}$ and $G$ in these regions, we classify each horizontal plane as turbulence-dominated if its horizontally averaged gradient Richardson number satisfies $\langle Ri_g\rangle_\perp(z)<1/4$, and as wave-dominated if $\langle Ri_g\rangle_\perp(z)>1/4$ (we verified that using the median instead gives qualitatively similar results). Each Voronoï cell is then assigned to a region according to the plane in which its particle is located, and preferential concentration is studied separately in each region. Figure \ref{fig:Fig12} shows the differences in the width of the PDFs of the normalized Voronoï volumes in each region at late times, for all fluid configurations and particles. 
In both fluid configurations, medium and large particles cluster more strongly in turbulence-dominated regions. The reduction of $\sigma_\mathcal{V}$ in wave-dominated regions is larger in the cooler case than in the warmer case. Remarkably, $\sigma_\mathcal{V}$ in wave-dominated regions remains well above the random Poisson value, even though turbulence is less intense in those regions (which will be confirmed next by the values of $\mathcal{Q}$ in those regions). This suggests once more that $S$ and $\Omega$ alone do not determine the clustering pattern in stratified flows. Settling of clusters from adjacent turbulent layers and turbophoresis can also contribute to this persistence.

Repeating the analysis of Fig.~\ref{fig:Fig10} separately for each region
(see Fig.~\ref{fig:Fig13}) reveals clear differences between regions for the same set of particles in the
same flow. In turbulence-dominated regions, $2\tau_p\mathcal{Q}$ behaves as in the full domain, reaching values of
up to $\approx -3$ in the smallest Voronoï cells for the large particles in the cooler case; see Fig.~\ref{fig:Fig13}(a). In wave-dominated regions, the signature of inertial clustering is still
present (convergence in small Voronoï cells and divergence in large ones), but its amplitude is several times smaller, with
$|2\tau_p\mathcal{Q}| \lesssim 0.6$ for all particle sets, see Fig.~\ref{fig:Fig13}(c). Small particles
show $2\tau_p\mathcal{Q} \approx 0$ in both regions, reminiscent of tracer-like behavior.

The buoyancy contribution $4\tau_p^2 G$ behaves differently, see Figs.~\ref{fig:Fig13}(b) and (d). In the warmer case its magnitude is similar in both regions,
and it decreases appreciably (by a factor $\approx 2$) only in the cooler case. As a result, in wave-dominated
regions both contributions become comparable, and the relative weight of the moisture-driven term is largest
precisely where the classical inertial mechanism is weakest.

Taken together, these results support two central conclusions. First, clustering in moist turbulence
does not appear to be controlled by vorticity and strain alone: the data are consistent with an additional, direct
contribution from the structures of the moisture field itself, as described at least by the $\mathcal{O}(\tau_p^2)$ term in
Eq.~\eqref{eq:divv_expanded}, and with possible nonlocal contributions of the buoyancy through the pressure Hessian (see Appendix \ref{app:expansion}). Second, particles behave differently depending on the local character of the flow: in
turbulence-dominated regions they display the classical inertial clustering expected from homogeneous turbulence,
while in wave-dominated regions, at the interfaces between vapor and liquid water, clustering is weaker but persists, and the contribution of the terms associated with buoyancy and moisture can become comparable to the classical one.

\section{Conclusions}

We studied the transport and clustering of inertial particles in the description of heavy point particles, using three-dimensional direct numerical simulations, in a moist Boussinesq model that includes water vapor, liquid water, and a parameterization for phase transitions, with turbulence sustained by Taylor--Green forcing. We considered two flow configurations, a cooler (less saturated) atmosphere with $N_s/N_u=0.76$, and a warmer (more saturated) one with $N_s/N_u=0.32$. Each case was seeded in the turbulent steady state with particles with Stokes numbers between $0.059$ and $0.54$, and Rouse numbers between $0.02$ and $0.33$, a range inspired by atmospheric parameters. Although the setup is idealized, it allowed us to address how phase transitions and moist stratification modify particle transport and clustering compared with dry stratified turbulence in the simpler case of one-way coupled particles.

Moist stratified turbulence shares several features with its dry counterpart, but also differs from it in important ways. The less saturated cases approach, however, the behavior observed in dry stratified flows and serves as a reference for comparison. In both configurations the flow is strongly anisotropic and organized in layers, and the perpendicular spectra follow a $k_\perp^{-5/3}$ power law as in the dry case. The vertical structure, however, is modified by moisture. The parallel spectra become shallower, closer to $k_\parallel^{-2}$, in the warmer case. This implies that there is more kinetic and potential energy available at small scales as saturation increases, affecting vertical flow structures and motions. The cooler case approaches the $k_\parallel^{-3}$ scaling of the dry case. Buoyancy fields remain anisotropic at all scales, while the kinetic energy partially recovers isotropy at small scales. The two configurations also differ in their stability. In the warmer case, a larger fraction of the domain has $0<Ri_g<1/4$ and is thus prone to instabilities, with the phase transitions favoring local overturning, while in the cooler case the probability is smaller, indicating a larger fraction of stably stratified, wave-dominated regions. As a result, turbulence-dominated layers coexist with wave-dominated layers of weaker turbulence, located at the interfaces between vapor-rich and liquid-water-rich regions.

This layered structure, pinned down to specific heights by the Taylor-Green geometry, affects particle transport. Horizontal dispersion is enhanced and vertical dispersion is suppressed. Particles with small Stokes numbers are vertically confined, with a subdiffusive $\langle r_\parallel^2\rangle\sim t^{1/2}$ mean square displacement. Large particles settle through the layers and escape this confinement, displaying ballistic vertical displacements. Multi-particle statistics are more sensitive to moisture than single-particle ones. Tetrad volumes grow more slowly than predicted by Richardson scaling in all cases, in agreement with previous studies of tracers in dry stratified turbulence~\cite{vanAartrijk2008}. The late-time, post-Richardson growth is nevertheless slower in the warmer case ($V\sim t$) than in the cooler case ($V\sim t^2$).

Vorono\"{\i} tessellations show that medium and large particles cluster significantly, while the smallest particles remain close to a random Poisson distribution. On average, the classical picture for particles with $\mathrm{St}<1$ remains valid: small Vorono\"{\i} cells sit in strain-dominated regions and large cells in vorticity-dominated regions, with a stronger contrast for larger particles. However, clustering does not appear to be controlled by strain and vorticity alone. A small $\tau_p$ expansion of the divergence of the particle velocity field shows that, at second order, a term $4\tau_p^2(\partial_z\mathbf{u}\cdot\nabla)b$ explicitly links the compressibility of the particle velocity field to buoyancy gradients, and hence to the moisture content of the flow. This term is expected to become relevant as $\mathrm{St}(N\tau_\eta)^2$ increases, and its contribution is indeed non-negligible for our medium and large particles: large Vorono\"{\i} cells are associated with positive values of this term, i.e., with regions where vertical velocity gradients are aligned with strong buoyancy gradients, as can occur at the interfaces between saturated and unsaturated regions. Other terms implicitly associated with the buoyancy field and moisture appear at the same order from the contribution of the pressure Hessian. Both the contribution of those terms, and the scaling of these terms with increasing Reynolds number, are relevant questions for atmospheric applications. 
Clustering is also spatially heterogeneous. In turbulence-dominated layers particles display classical inertial clustering, while in wave-dominated layers the first-order inertial contribution is several times weaker and the buoyancy term becomes comparable to it. Clustering is reduced in these layers, more strongly in the cooler case, but remains well above that of a random distribution in both configurations.

The results suggest that the spatial organization of moisture can provide an additional mechanism affecting inertial particle accumulation in stratified turbulence. Estimates of clustering, and thus of collision rates in moist environments, may need to account for the large-scale moisture structure of the flow, and not only for the local small-scale strain and vorticity. Our model is, however, highly simplified. Condensation is instantaneous, and governed by a saturation profile with a uniform vertical gradient. Particles obey a linear drag law, are one-way coupled, and neither grow by condensation nor collide. Finally, Reynolds numbers are moderate. We consider this study a first step towards the development of models in which particles can grow or evaporate based on the local saturation, affect the local saturation as they change size, and eventually collide.

\begin{acknowledgments}
The authors acknowledge support from UBACyT Grant No.~20020220300122BA, and from proyecto REMATE of Redes Federales de Alto Impacto, Argentina.
\end{acknowledgments}

\appendix

\section{Detailed formulation of the moist stratified model\label{app:model}}

For a dry linearly stratified atmosphere with no phase changes, the Boussinesq approximation equations are \cite{Vallis}
\begin{equation}
        \frac{D{\bf u}}{Dt} = -\boldsymbol{\nabla} \left(\frac{p}{\rho_0}\right) + b\hat{\boldsymbol{z}} + \nu \nabla^2 {\bf u},
\end{equation}
\begin{equation}
    \frac{D b}{D t} +  N^2u_z = \kappa \nabla^2 b,
\end{equation}
\begin{equation}
    \boldsymbol{\nabla}\cdot{\bf u} = 0,
\end{equation}
where ${\bf u}({\bf x},t)$ is the velocity field, $p$ is the correction to the hydrostatic pressure, $\rho_0$ is a constant background density, 
$b$ is the buoyancy, $N^2$ is the Brunt-Väisälä frequency of dry air, $\nu$ is the kinematic viscosity, and $\kappa$ a diffusivity. The buoyancy is $b = g \theta'/\theta_0$, where $\theta'$ is the correction to the background potential temperature, and $\theta_0$ is a reference value for the potential temperature. The potential temperature is defined as $\theta = T(p_0/p)^{R/c_p}$, where $T$ is the temperature, $p_0$ is the reference pressure, $R$ is the gas constant of dry air, and $c_p$ is the specific heat at constant pressure.

To incorporate moisture and phase changes, the model in \cite{Marsico} assumes a uniform vertical background gradient of the equivalent potential temperature, as well as of other relevant thermodynamic quantities. Note that this approximation is not strictly valid throughout the troposphere, where the stratification exhibits significant vertical variability. 
The equivalent potential temperature is given by
\begin{equation}
    \theta_e = \theta e^{Lr_v/(c_pT)},    
\end{equation}
where $L$ is the latent heat of water vapor, and $r_v$ is the water vapor mixing ratio. For the anomalies (i.e., the fluctuations around the background) we can linearize this equation and write \cite{stevens2005,Emanuel} (here and in the following, all primed variables are corrections to the background values),
\begin{equation}
    \theta_e' = \theta' + Lr_v'/c_p.    
\end{equation}
Each parcel can have water vapor or its excess in liquid water. This is determined by a prescribed saturation mixing ratio,
$r_{vs}^{(tot)}$, which is assumed to depend only on $z$. The total water mass mixing ratio,
$r$, of each parcel is
\begin{equation}
    r = r_v + r_l,
\end{equation}
where $r_v$ is the vapor mixing ratio and $r_l$ is the same for the liquid phase. Saturation takes place when $r>r_{vs}^{(tot)}$. Therefore,
\begin{equation}
 r_v = \min \{r_t,r_{vs}^{(tot)} \},
\label{eq:r_v_apendix}
\end{equation}
\begin{equation}
 r_l = \max \{ 0,r_t-r_{vs}^{(tot)} \}.
\label{eq:r_l_apendix}
\end{equation}

Neglecting for the moment viscosity and diffusion, the equations for the fluid velocity, the equivalent potential temperature
fluctuations, and the mixing ratio anomaly under the Boussinesq approximation are 
\begin{equation}
        \frac{D{\bf u}}{Dt} = -\boldsymbol{\nabla} \left(\frac{p}{\rho_0}\right) + b\hat{\boldsymbol{z}},
        \label{eq:Boussinesq_dry_apendix}
\end{equation}
\begin{equation}
        \frac{D \theta_e'}{Dt} = - \frac{d\overline{\theta}_e}{dz}w,
\end{equation}
\begin{equation}
        \frac{Dr'}{Dt} = - \frac{d\overline{r}}{dz}w,
        \label{eq:Boussinesq_water_apendix}
\end{equation}
where the overbars denote background quantities, and $w = u_z$. In these equations the buoyancy is given by
\begin{equation}
    b = g \left( \frac{\theta'}{\theta_0} + R^* r_v' - r_l' \right),
\end{equation}
with $R^* = R_v/R-1 \approx 0.61$, where $R_v$ is the gas constant of vapor.

Assuming the background is at equilibrium and defining the excess in the saturation mixing ratio allowed for the anomalies, $r_{vs}$, such that Eqs.~\eqref{eq:r_v_apendix} and \eqref{eq:r_l_apendix} can be written solely in terms of the anomalies and of $r_{vs}$, we can define buoyancy anomalies for the unsaturated (vapor) and saturated (liquid) phase $b_u$ and $b_s$, respectively, as 
\begin{equation}
    b_u = g\left[\frac{\theta_e}{\theta_0}+\left(R_{vd} - \frac{L_v}{c_p\theta_0}\right)r_t\right],
\end{equation}
\begin{equation}
    b_s = g\left[\frac{\theta_e}{\theta_0}+\left(R_{vd} - \frac{L_v}{c_p\theta_0}+1\right)r_{vs}-r_t\right].
\end{equation}

We can then rewrite Eqs.~\eqref{eq:Boussinesq_dry_apendix}--\eqref{eq:Boussinesq_water_apendix}, adding dissipation and diffusion and assuming for simplicity the same diffusion coefficient for the two buoyancy fields, as \cite{Marsico}
\begin{equation}
        \frac{D{\bf u}}{Dt} = -\nabla \left(\frac{p}{\rho_0}\right) + (b_u\Theta_u + b_s\Theta_s)\hat{\boldsymbol{z}} + \nu \nabla^2 {\bf u},
        \label{eq:Boussinesq_moist_apendix}
\end{equation}
\begin{equation}
        \frac{D b_u}{Dt} = -N_u^2w + \kappa \nabla^2b_u,
        \label{eq:B_u_apendix}
    \end{equation}
\begin{equation}
        \frac{D b_s}{Dt} = -N_s^2w + \kappa \nabla^2b_s,
        \label{eq:B_s_apendix}
\end{equation}
The Heaviside function $\Theta_u = \Theta(b_u-b_s)$, and $\Theta_s = 1 - \Theta_u$, define pointwise which buoyancy field controls the buoyancy of each parcel, based on whether they are saturated or not. Finally, the square of the  Brunt-Väisälä (or buoyancy) frequencies of each phase are given by
\begin{equation}
    N^2_u = g\frac{d}{dz}\left[\frac{\overline{\theta}_e}{\theta_0}+\left(R_{vd} - \frac{L_v}{c_p\theta_0}\right)\overline{r} \right],
\end{equation}
\begin{equation}
    N^2_s = g\frac{d}{dz}\left[\frac{\overline{\theta}_e}{\theta_0}+\left(R_{vd} - \frac{L_v}{c_p\theta_0}+1\right)\overline{r}_{vs} - \overline{r} \right].
\end{equation}
Once the values of $N_u$ and $N_s$ are prescribed (i.e., the background values), Eqs.~\eqref{eq:Boussinesq_moist_apendix}--\eqref{eq:B_s_apendix} are a closed set of equations provided the velocity field ${\bf u}$ is solenoidal.

\section{Small $\tau_p$ expansion for inertial particles in dry and moist stratified flows}
\label{app:expansion}

Here we present a derivation of the expansion of the particle velocity divergence in powers of $\tau_p$, following the approach of Maxey \cite{Maxey_1987}, and
identify leading-order buoyancy corrections in
stratified flows.
In the following, $p$ denotes the pressure divided by the reference mass density, $p/\rho_0$, and the buoyancy $b$ is a generic field with units of acceleration, so that the carrier flow satisfies
\begin{equation}
    \frac{D\mathbf{u}}{Dt}
    =
    -\boldsymbol{\nabla} p
    +b\,\hat{\boldsymbol{z}}
    +\nu\nabla^2\mathbf{u},
    \qquad
    \boldsymbol{\nabla}\cdot\mathbf{u}=0 .
\end{equation}

\subsection{Expansion of the particle velocity}

The particle velocity $\mathbf{v}$ satisfies
\begin{equation}
    \frac{d\mathbf{v}}{dt}
    =
    -\frac{1}{\tau_p}(\mathbf{v}-\mathbf{u})
    -g' \hat{\boldsymbol{z}},
\end{equation}
where $g' \equiv g(1-\rho_0/\rho_p)$ is the reduced
gravity and $\mathbf{u}$ is the fluid velocity evaluated at the particle position. We write
\begin{equation}
    \mathbf{v}
    =
    \mathbf{u}
    +\tau_p\mathbf{v}_1
    +\tau_p^2\mathbf{v}_2
    +\mathcal{O}(\tau_p^3),
\end{equation}
and expand the Lagrangian derivative along the particle trajectory as
\begin{equation}
    \frac{d}{dt}
    =
    \frac{D}{Dt}
    +
    \tau_p\mathbf{v}_1\cdot\boldsymbol{\nabla}
    +\mathcal{O}(\tau_p^2),
\end{equation}
where $D/Dt = \partial_t + \mathbf{u}\cdot\nabla$ is the material
derivative along the fluid trajectory as before. Substituting and collecting powers of $\tau_p$, one finds to first order
\begin{equation}
    \mathbf{v}_1
    =
    -\left(
        \frac{D\mathbf{u}}{Dt}
        +
        g'\hat{\boldsymbol{z}}
    \right)
    \equiv
    -\mathbf{A},
\end{equation}
and at second order, writing
$\mathbf{v}=\mathbf{u}-\tau_p(d\mathbf{v}/dt+g'\hat{\boldsymbol{z}})$ with
$d\mathbf{v}/dt = D\mathbf{u}/Dt
+\tau_p[D\mathbf{v}_1/Dt+(\mathbf{v}_1\cdot\boldsymbol{\nabla})\mathbf{u}]
+\mathcal{O}(\tau_p^2)$,
\begin{equation}
    \mathbf{v}_2
    =
    \frac{D\mathbf{A}}{Dt} +
    (\mathbf{A}\cdot\boldsymbol{\nabla})\mathbf{u}.
\end{equation}
The full expansion to second order is therefore
\begin{equation}
    \mathbf{v}
    =
    \mathbf{u}
    -\tau_p\mathbf{A}
    +
    \tau_p^2
    \left[
        \frac{D\mathbf{A}}{Dt}
        \mathbin+
        (\mathbf{A}\cdot\boldsymbol{\nabla})\mathbf{u}
    \right]
    +\mathcal{O}(\tau_p^3).
\end{equation}
As $g'\hat{\boldsymbol{z}}$ is uniform, the terminal
settling velocity $W=\tau_p g'$ enters $\boldsymbol{\nabla}\cdot\mathbf{v}$ only at
$\mathcal{O}(\tau_p^3)$ in this ordering.

\subsection{Divergence at first order}

Taking the divergence and using $\boldsymbol{\nabla}\cdot\mathbf{u}=0$ and
$\boldsymbol{\nabla}\cdot(g' \hat{\boldsymbol{z}})=0$, the first-order term gives
\begin{equation}
    \boldsymbol{\nabla}\cdot\mathbf{A}
    =
    \boldsymbol{\nabla}\cdot\frac{D\mathbf{u}}{Dt}
    =
    (\partial_i u_j)(\partial_j u_i)
    =
    S^2 - \Omega^2,
\end{equation}
with $S_{ij} = (\partial_i u_j + \partial_j u_i)/2$, 
$\Omega_{ij} = (\partial_i u_j - \partial_j u_i)/2$, 
$S^2 = S_{ij}S_{ij}$, and $\Omega^2 = \Omega_{ij}\Omega_{ij}$. 
Thus
\begin{equation}
    \boldsymbol{\nabla}\cdot\mathbf{v}
    =
    -\tau_p(S^2-\Omega^2)
    +\mathcal{O}(\tau_p^2),
\end{equation}
which is the classical result: to first order, particle clustering
is controlled entirely by the local strain and vorticity of the
carrier flow, with no explicit dependence on buoyancy or moisture.
Note that buoyancy does not appear explicitly at this order because
$\boldsymbol{\nabla}\cdot(D\mathbf{u}/Dt)$ is a purely kinematic quantity. It is not completely
absent, however: the divergence of the momentum equation gives
$\nabla^2 p = -(S^2-\Omega^2) + \partial_z b$, so the buoyancy
contribution is absorbed by the pressure field, and $b$ affects
clustering at this order only implicitly, through its effect on the
velocity gradients.

\subsection{Buoyancy correction at second order}

For the second-order term, we use the identity
\begin{equation}
    \boldsymbol{\nabla}\cdot
    \left[
        \frac{D\mathbf{A}}{Dt} +
        (\mathbf{A}\cdot\boldsymbol{\nabla})\mathbf{u}
    \right]
    =
    2 \frac{D}{Dt}(S^2-\Omega^2)
    +2\,\mathrm{tr}(\boldsymbol{\nabla}\mathbf{u})^3,
\end{equation}
which follows from incompressibility: the cross terms
$(\partial_i u_j)(\partial_j A_i)$ and $(\partial_i A_j)(\partial_j u_i)$
generated by the two contributions are equal after relabeling dummy
indices and therefore add, and
$\partial_j A_i = D(\partial_j u_i)/Dt + (\partial_j u_k)(\partial_k u_i)$.
Here $\mathrm{tr}(\boldsymbol{\nabla}\mathbf{u})^3
= (\partial_i u_j)(\partial_j u_k)(\partial_k u_i) = -3R$.
The material derivative of $S^2-\Omega^2$ is obtained
from the evolution equation for the velocity-gradient tensor,
\begin{equation}
    \frac{D}{Dt}(\partial_j u_i)
    =
    -(\partial_j u_k)(\partial_k u_i)
    -\partial_i\partial_jp
    +\nu\partial_j\nabla^2u_i
    +\delta_{iz}\partial_jb.
\end{equation}
Multiplying by $2 \partial_i u_j$ and using the symmetry
of the pressure Hessian,
\begin{equation}
    \frac{D}{Dt}(S^2-\Omega^2)
    =
    -2\,\mathrm{tr}(\boldsymbol{\nabla}\mathbf{u})^3
    -2S_{ij}\,\partial_i\partial_j p
    +2\nu\,(\partial_i u_j)\,\partial_j\nabla^2 u_i
    +2\,(\partial_z u_j)\,\partial_j b .
\end{equation}
The buoyancy contribution,
$(\partial_z u_j)\,\partial_j b = (S_{zj}+\Omega_{zj})\,\partial_j b$,
contains both a strain and a rotation part: the latter arises from
baroclinic vorticity generation, which also modifies $\Omega^2$ and
cannot be omitted.
Combining this with the first-order result,
\begin{equation}
    \boldsymbol{\nabla}\cdot\mathbf{v}
    =
    -\tau_p(S^2-\Omega^2)
    +
    \tau_p^2
    \left[
        -2\,\mathrm{tr}(\boldsymbol{\nabla}\mathbf{u})^3
        -4S_{ij}\,\partial_i\partial_j p
        +4\nu\,(\partial_i u_j)\,\partial_j\nabla^2 u_i
        +4 (S_{zj} + \Omega_{zj}) \partial_j b
    \right]
    +
    \mathcal{O}(\tau_p^3).
    \label{eq:app_full}
\end{equation}

The first stratification correction explicit on the buoyancy is therefore given by $4\tau_p^2\,(S_{zj}+\Omega_{zj})\,\partial_j b$, 
which couples the vertical components of the velocity-gradient tensor (strain and rotation) to the buoyancy gradient.
Note that the pressure Hessian also contains buoyancy contributions, as $\nabla^2 p$ depends on $\partial_z b$; 
the separation into an explicit buoyancy term and the remaining terms is therefore representation dependent,
although $4\tau_p^2\,(S_{zj}+\Omega_{zj})\,\partial_j b$ still corresponds to the local explicit contribution. In fact, for a pressure close to hydrostatic balance, $\partial_z p \approx b$, the pressure Hessian term contributes $-8 \tau_p^2 S_{zj} \partial_j b + 4 \tau_p^2 S_{zz} \partial_z b$, and therefore our analysis should be considered as a qualitative study on whether clustering correlates with contributions from the gradient of $b$. In particular, in the moist Boussinesq model used here,
$b = b_u\Theta_u + b_s\Theta_s$, so that away from interfaces
$\boldsymbol{\nabla} b = \Theta_u\boldsymbol{\nabla} b_u + \Theta_s\boldsymbol{\nabla} b_s$, and
Eq.~\eqref{eq:app_full} depends on the moisture content of
each fluid parcel. 
At interfaces $b$ is continuous and $\boldsymbol{\nabla} b$ remains bounded but discontinuous; singular contributions appear only in second derivatives of $b$, which do not enter Eq.~\eqref{eq:app_full} explicitly.
All this becomes relevant when $\tau_p N^2\tau_\eta = \textrm{St}\,(N\tau_\eta)^2$ is not negligible, and it provides the
mechanism by which moisture structures directly imprint on the
clustering pattern of sufficiently inertial particles. As in our simulations $N \tau_\eta$ is larger than in applications, a study of the scaling of this term (including the scaling of gradients) with increasing Reynolds number becomes a relevant problem left for future studies.

\bibliographystyle{apsrev4-2}  
\bibliography{biblio}          
\end{document}